\documentclass[%
 reprint, 
 amsmath,amssymb,
 aps,
 prd,
 longbibliography, 
]{revtex4-2}

\usepackage{appendix}
\usepackage{graphicx}
\usepackage{duckuments}
\usepackage[dvipsnames]{xcolor}
\usepackage{booktabs}
\usepackage{hyperref}
\hypersetup{
    colorlinks=true,
    linkcolor=teal,
    urlcolor=cyan,
    citecolor=teal,
}

\begin{document}


\title[HG map reconstruction]{Beam-weighted mirror surface representation using Hermite-Gauss functions:\\ an alternative to Zernike polynomials}

\author{F.~A.~Feldmann}
\affiliation{Nikhef - National Institute for Subatomic Physics
Science Park 105, 1098 XG Amsterdam, The Netherlands}
\affiliation{Faculty of Applied Sciences, Delft University of Technology, Lorentzweg 1, 2628 CJ Delft, The Netherlands}

\author{A.~Bianchi}
\affiliation{Nikhef - National Institute for Subatomic Physics
Science Park 105, 1098 XG Amsterdam, The Netherlands}
\affiliation{Vrije Universiteit Amsterdam
De Boelelaan 1085, NL-1081 HV Amsterdam, The Netherlands}

\author{A.~Soflau}
\affiliation{Nikhef - National Institute for Subatomic Physics
Science Park 105, 1098 XG Amsterdam, The Netherlands}
\affiliation{Vrije Universiteit Amsterdam
De Boelelaan 1085, NL-1081 HV Amsterdam, The Netherlands}

\author{A.~Freise}
\affiliation{Nikhef - National Institute for Subatomic Physics
Science Park 105, 1098 XG Amsterdam, The Netherlands}
\affiliation{Vrije Universiteit Amsterdam
De Boelelaan 1085, NL-1081 HV Amsterdam, The Netherlands}

\author{A.~C.~Green}
\affiliation{Nikhef - National Institute for Subatomic Physics
Science Park 105, 1098 XG Amsterdam, The Netherlands}
\affiliation{Department of Gravitational Waves and Fundamental Physics, Maastricht University, P.O. Box 616, 6200 MD Maastricht}

\date{\today}

\begin{abstract}
High-resolution mirror surface maps are routinely incorporated into optical simulations of interferometers to predict scattering, optical loss, and higher-order mode generation, with particular relevance to the performance of gravitational-wave detectors such as the next-generation Einstein Telescope. 
These maps are commonly analysed using Zernike polynomials, whose orthogonality over the full mirror aperture does not reflect the Gaussian spatial profile of the cavity eigenmode. 
We introduce an alternative representation based on Hermite-Gauss modes, with expansion coefficients obtained from a Gaussian-weighted least-squares fit that prioritises the beam region while preserving the measured surface. 
The method introduces two physically motivated spatial scales: the Hermite-Gauss basis waist and the Gaussian weighting width. 
Their values are selected based on optical coupling accuracy and found to be robust across truncation orders and independent mirror maps. 
At fixed truncation order, the combined use of a Hermite-Gauss basis and weighted fitting reduces total optical coupling error in our models by up to five orders of magnitude compared with conventional, uniformly weighted Zernike fitting. It also reduces reconstruction errors within the beam region by approximately a factor of seven. 
These improvements are consistently observed for mirror maps from Virgo, LIGO, and ETpathfinder, using the simple parameter prescription $w_0=w_b$ and $w_{\mathrm{gauss}}\approx1.4w_b$. 
The proposed representation therefore provides a compact, physically motivated alternative for modelling mirror surface distortions in precision optical interferometers, particularly when accurate prediction of optical mode coupling is the primary objective.
\end{abstract}

\maketitle

\section{Introduction}
The performance of high-finesse Fabry-Perot cavities is highly sensitive to nanometre-scale surface irregularities in the cavity mirrors~\cite{jaffe2021aberrated, photonics12070670, Benedikter_2015}. 
Ideally, the optical system sustains a stable fundamental Gaussian eigenmode~\cite{Kogelnik:66}, however in practice, residual fabrication and coating defects introduce distortions during reflection and transmission that couple optical power into higher-order modes and increase optical loss~\cite{Bond_2012, Straniero:15}. 
Design, fabrication, and diagnostic evaluation of such systems thus depend on accurate descriptions of the optical components and their interaction with the optical field.

Zernike polynomials~\cite{Zernike} are widely used for representing optical surfaces due to their completeness and orthogonality on the unit disk. 
They efficiently describe low-order aberrations such as tilt, curvature, and astigmatism. 
However, their ability to represent optical surfaces has limitations, noted in interferometry and across adaptive, freeform, and biomedical optics ~\cite{wang2022accuracy,iskander2002modeling,ye2017review}. 
Their orthogonality is defined under a uniform measure over the full aperture, whereas the incident optical field can have a significantly different shape, such as a Gaussian beam. 
As a result, a truncated Zernike expansion may allocate representational power to regions of the aperture that contribute weakly to optical coupling while requiring relatively high orders to capture beam-relevant surface structure. 
Truncation can also introduce oscillatory artefacts near the aperture boundary, reminiscent of Gibbs ringing~\cite{Hewitt1979}. 
More fundamentally, because Zernike polynomials are not well matched to the eigenmodes of the paraxial cavity field, a compact surface representation does not necessarily translate into an accurate or compact representation of the resulting optical field. 
This mismatch can limit both interpretability and computational efficiency when optical metrics are of primary interest. 
Therefore, the choice of surface representation is an active design choice governed by both geometry and application~\cite{cakmakci2008optimal,kaya2013hybrid}, and alternatives such as Zernike-Gauss polynomials~\cite{mahajan1995zernike} and rescaling of the basis~\cite{czuchnowski2022zernike} have been explored.

These considerations are particularly important for gravitational-wave detectors such as LIGO~\cite{AdvancedLIGO}, Virgo~\cite{AdvancedVirgo}, and KAGRA~\cite{KAGRA}, which employ kilometre-scale Fabry-Perot interferometers operating close to the fundamental Gaussian mode. 
Imperfections of the optical surfaces generate scattered light and in-cavity beam distortions that increase optical loss, degrade squeezed-light performance~\cite{McCuller2021,Toyra17,Korobko26, KunnsBrown26}, couple environmental disturbances into the gravitational-wave readout through interferometer control systems~\cite{Maggiore25, Taipa23}, and can drive transient effects such as parametric instabilities~\cite{Evans15}. 
This has motivated extensive efforts to characterise gravitational-wave detector optics \cite{pinard2016mirrors,Degallaix2019} and to create accurate models of optical imperfections that can guide improvements in detector performance \cite{vajente2014situ}. This work includes developing analytical and finite element methods \cite{hello1990analytical, king2015modeling, jia2021point, rosauer2025demonstration}, proposing optimised mirror surface topologies \cite{richardson2022optimizing,tao2026optimizing}, and speeding up optical simulations~\cite{brown2016fast}.

Future third-generation detectors such as the Einstein Telescope~\cite{ETCDR,ET2020DRU,ET2025DL} are now in development, targeting an order-of-magnitude improvement in sensitivity together with an extended detection bandwidth~\cite{ETbluebook, ETCoBA}.
The projected performance of such detectors must be established through predictive optical simulations that accurately quantify mirror-induced mode coupling and optical loss before construction. Prototype facilities like ETpathfinder~\cite{Utina} complement these efforts by testing critical new hardware.

High-resolution surface metrology is routinely incorporated into such simulations~\cite{DEGALLAIX2020100587, app8122338, Sieber:16}. 
So-called \textit{mirror maps} encode the measured height variations across the aperture and serve as inputs to optical propagation models, making their representation a critical factor in predictive accuracy~\cite{photonics12070670}.

In this work, we represent measured mirror maps in a \textbf{Hermite-Gauss (HG)} basis and determine the expansion coefficients using a \textbf{weighted least-squares (WLS)} procedure. 
The WLS formulation minimises a Gaussian-weighted residual, thereby emphasising the beam region while suppressing edge contributions without modifying the data. 
The method, which we will refer to as \textit{HG reconstruction} or \textit{HG representation}, introduces two parameters beyond the truncation order: the HG basis waist ($w_0$), which sets the spatial scale of the Gaussian envelope of the HG basis functions, and the Gaussian weighting width ($w_\mathrm{gauss}$), which sets the spatial scale of the weighting function used in the fit. 
Both are defined relative to the interferometer beam radius ($w_b$), taken here as the $1/e^2$ intensity radius of the Gaussian optical field at the mirror surface. 

We show that, at fixed model dimensionality (i.e. identical numbers of basis functions), the HG representation reduces total optical coupling error by up to five orders of magnitude compared with conventional, uniformly weighted Zernike fitting. 
Within the beam region, RMS errors are reduced by approximately a factor of seven.
This improvement is robust across mirror maps from Virgo, LIGO, and ETpathfinder datasets and does not require per-map tuning, with the reconstruction fully specified by the beam radius through $w_0 = w_b$ and $w_\mathrm{gauss} \approx 1.4 w_b$.
The improvement results from the combination of two ingredients: the Gaussian weighting of the fit provides the larger part of the reduction in coupling error, while the HG basis provides a further reduction and better preserves the measured surface outside the beam region.
These results establish HG representations as a physically motivated and efficient alternative to Zernike polynomials for modelling mirror surface distortions in simulations of precision optical interferometers.

The paper is structured as follows. 
Section~\ref{sec:FOMs} defines three metrics for evaluating the fidelity of a mirror map reconstruction and compares the resulting performance of equivalently complex Zernike and HG reconstructions for a representative example using Virgo mirror data. 
Section~\ref{sec:Math} then defines the mathematical framework for the HG (WLS) reconstruction method and optical figures of merit, while Section~\ref{sec:params} provides motivation and guidance on the parameters that must be chosen to use the HG (WLS) method, and verifies the findings using LIGO and ETpathfinder map data as further examples.

\section{Representing mirror maps with polynomial-based expansions}\label{sec:FOMs}

We compare HG ($w_0 = w_b$, $w_\mathrm{gauss} \approx 1.4 w_b$) and Zernike reconstructions at identical model complexity using three complementary metrics: spatial-domain residuals, spatial-frequency fidelity, and optical coupling coefficients. 
The latter provide the most direct measure of reconstruction accuracy for interferometer simulations, as they quantify errors in the optical mode content generated by the reconstructed surface.
The Zernike reconstruction is taken in its conventional form, with uniform weighting over the full aperture.
In this form, the polynomials are orthogonal, so that each coefficient is independent of the others and of the truncation order. Their orthogonality also makes the coefficients readily interpretable in terms of individual surface aberrations, motivating their widespread use. 

The methods are evaluated using the mirror map of optic EM02, a current Virgo end-test-mass mirror ($R = 150$ mm, $w_b = 56$ mm).
Piston, tilt, and curvature are removed prior to analysis using Gaussian-weighted overlap integrals, following the procedure described in~\cite{Bianchi2026}. 
Both representations are truncated at $n_\mathrm{max}=12$, yielding identical numbers of basis functions and therefore identical dimensionality. 
This provides a representative point for comparing the two bases, with the dependence of the reconstruction performance on the truncation order examined in Section~\ref{sec:nmax}.

\subsection{Spatial-domain reconstruction fidelity}

\begin{figure*}[htb]
    \centering
    \includegraphics[width=1.0\textwidth]{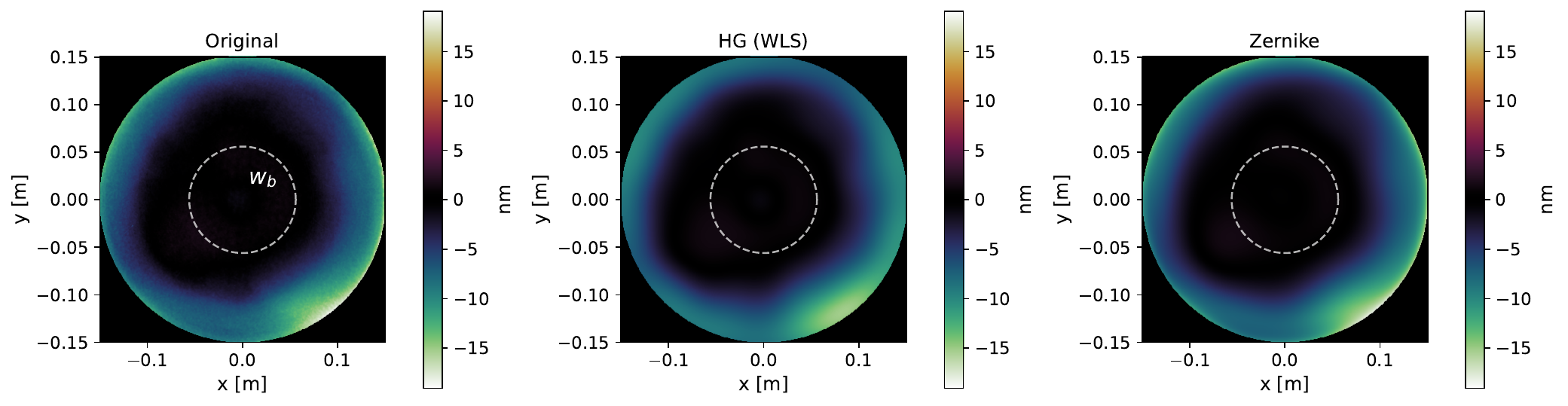} 
    \caption{Two-dimensional maps of the Virgo EM02 surface (left), HG reconstruction (centre), and Zernike reconstruction (right). All maps are shown over the full aperture. The dashed circle indicates the beam radius $w_b$, defining the region of dominant optical sensitivity.} 
    \label{fig:maps_2d}
\end{figure*}

\begin{figure*}[htb]
    \centering
    \includegraphics[width=0.7\textwidth]{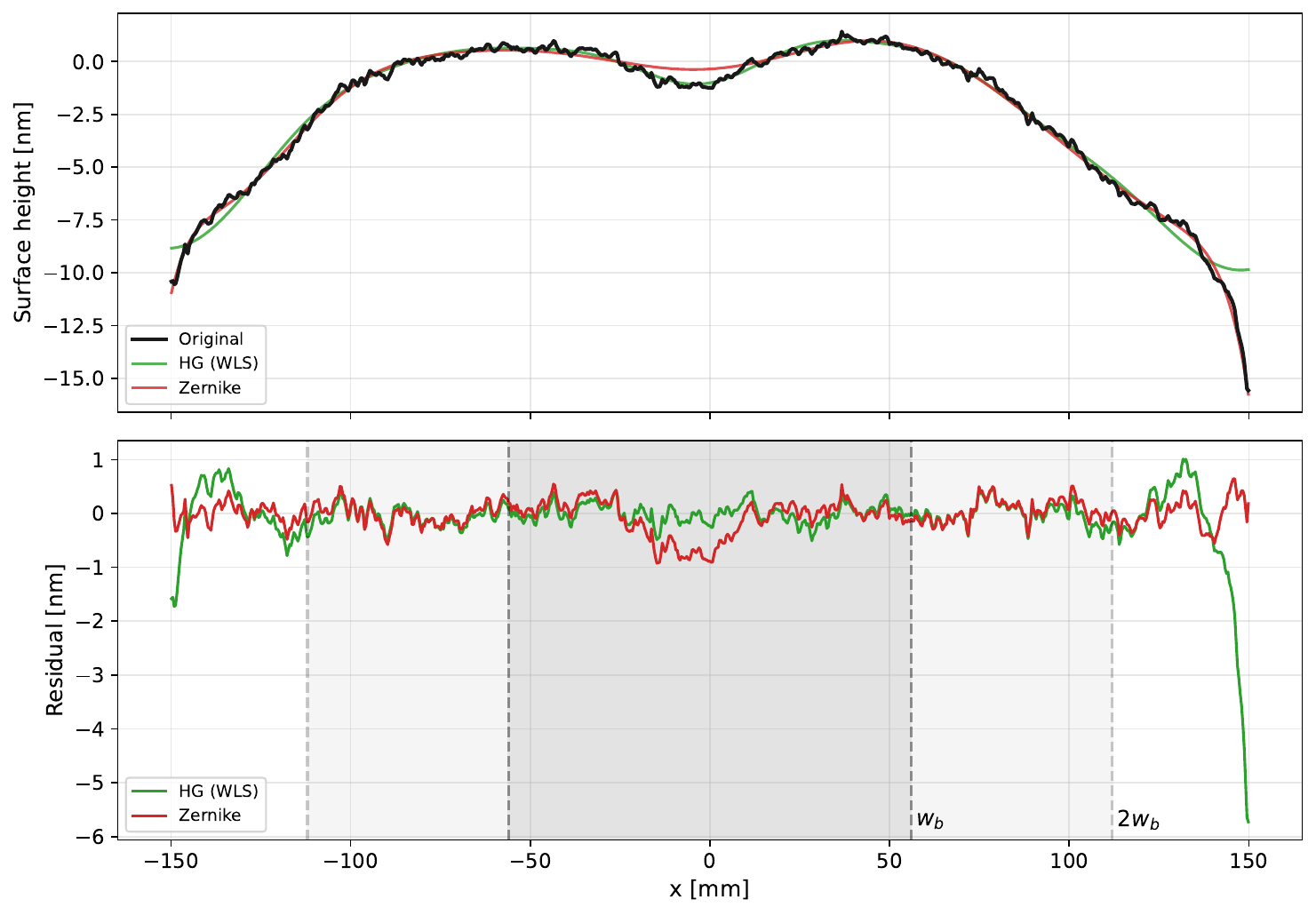}
    \caption{Central horizontal cross-section of the Virgo EM02 mirror map at $n_\mathrm{max}=12$, comparing the original surface (black), HG  reconstruction (green), and Zernike reconstruction (red). The lower panel shows the corresponding residuals. Vertical dashed lines indicate $w_b$ and $2w_b$, with shaded regions denoting the optically relevant domain.}
    \label{fig:cross_section}
\end{figure*}

Figure~\ref{fig:maps_2d} presents the original mirror map together with the HG and Zernike reconstructions. 
To highlight local reconstruction differences, Figure~\ref{fig:cross_section} provides a central horizontal cross-section of the original map, the two reconstructions, and their residuals (original minus reconstruction).
Within the beam region ($|x| \lesssim w_b$), where the optical field is concentrated, the HG reconstruction closely follows the local surface structure, with residuals remaining at sub-nanometre level and showing no coherent spatial bias. 
In contrast, the Zernike reconstruction exhibits larger structured deviations in the same region, including a pronounced local extremum near the beam centre. 
Outside the beam region ($|x| \gtrsim w_b$), the behaviour reverses: Zernike polynomials more accurately reproduce the large-scale surface figure. 
The HG reconstruction progressively loses accuracy with increasing radius and undergoes a characteristic roll-off at the aperture edge, reflecting the localisation of the HG basis (Equation~\ref{eq:u_nm_z0}) and the Gaussian weighting towards the beam region.

\begin{figure*}[htb]
    \centering
    \includegraphics[width=0.8\textwidth]{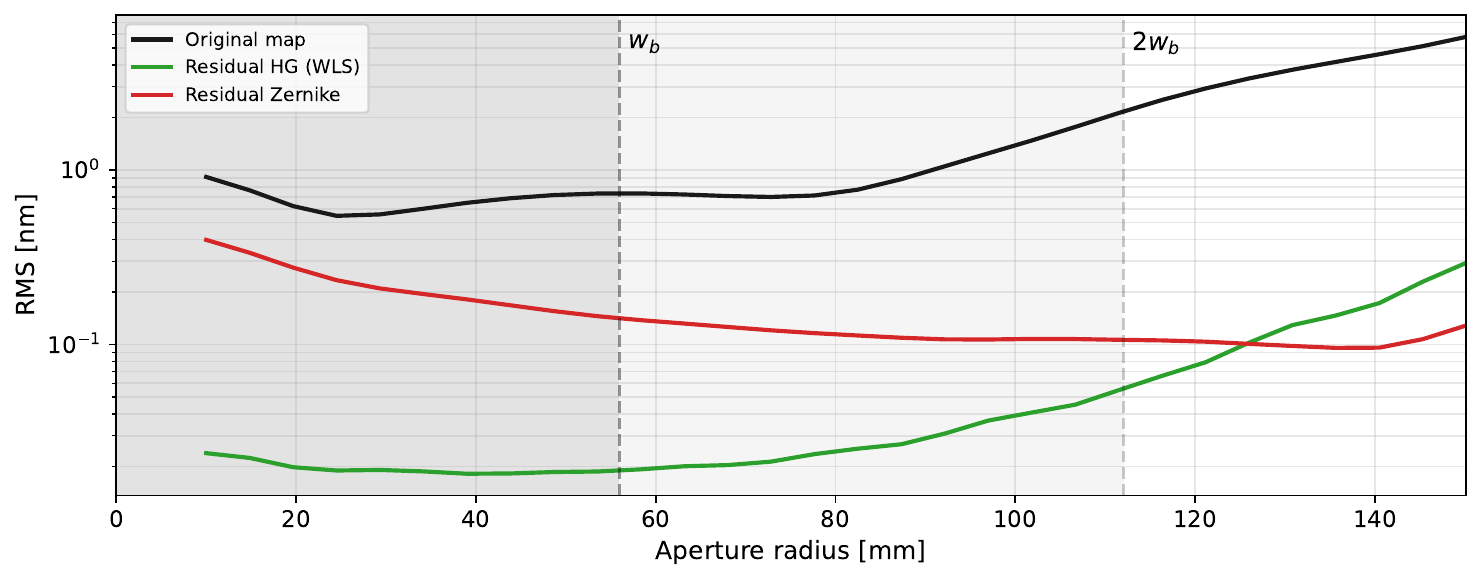}
    \caption{Residual RMS as a function of aperture radius for HG and Zernike reconstructions at $n_\mathrm{max}=12$, computed over disks of increasing radius $R$. Residual maps are low-pass filtered ($f_{\max}=50\ \mathrm{m^{-1}}$) prior to evaluation. HG reconstruction achieves significantly lower RMS within the beam region, while Zernike polynomials provide lower residual error at large radii.}
    \label{fig:rms_vs_radius}
\end{figure*}

Figure~\ref{fig:rms_vs_radius} quantifies how the reconstruction error varies with distance from the beam centre. 
For each reconstruction, we evaluate the RMS of the residual map within circular apertures of increasing radius $R$,
\begin{equation}
\mathrm{RMS}(R)=
\left[
\frac{1}{N(R)}
\sum_{r_i\le R}
\left(
M_i-M_{\mathrm{rec},i}
\right)^2
\right]^{1/2},
\end{equation}
where the summation extends over all valid pixels satisfying $r_i\le R$, and
$N(R)$ is the corresponding number of pixels.
This cumulative metric reveals how reconstruction accuracy changes from the centre of the optic towards the aperture edge. 
In interferometric applications, where the optical field occupies only a fraction of the mirror surface, it provides a more informative measure than a single global RMS by distinguishing errors inside the beam region from those at larger radii.
The RMS of the original map has a shallow minimum at small radii, reflecting partial cancellation between residual low-order figure components in the central region. 
Beyond $R \sim 80\,\mathrm{mm}$, the RMS increases monotonically as progressively larger portions of the surface, containing additional mid- and high-spatial-frequency structure, are included. 

Polynomial-based reconstructions at finite truncation order have a limited spatial-frequency bandwidth: they represent large-scale surface structure more effectively than fine-scale features, with the range of representable structure depending on $n_\mathrm{max}$~\cite{Bianchi2026, phd.bond2014}. 
As a result, residual RMS values can be dominated by high-spatial-frequency content that lies outside the representational bandwidth of both bases.
To enable a meaningful comparison, the residual maps used to generate figure~\ref{fig:rms_vs_radius} were low-pass filtered ($f_\mathrm{max}=50 \,\mathrm{m^{-1}}$) prior to evaluation. 
The residual RMS then reflects differences in resolved structure rather than being dominated by missing high-frequency content. 
No such filtering is applied to reconstructed maps used in simulations.

Within the beam region ($R \lesssim w_b$), the HG reconstruction achieves an RMS reduction of approximately $7.4\times$ relative to the Zernike decomposition. 
This indicates a substantially more complete reconstruction of the underlying surface structure within the optically relevant region. 
Beyond this scale, the advantage diminishes, and Zernike polynomials yield a lower RMS over the full aperture.

\subsection{Spatial-frequency representation}

\begin{figure*}[htb]
    \centering
    \includegraphics[width=0.8\textwidth]{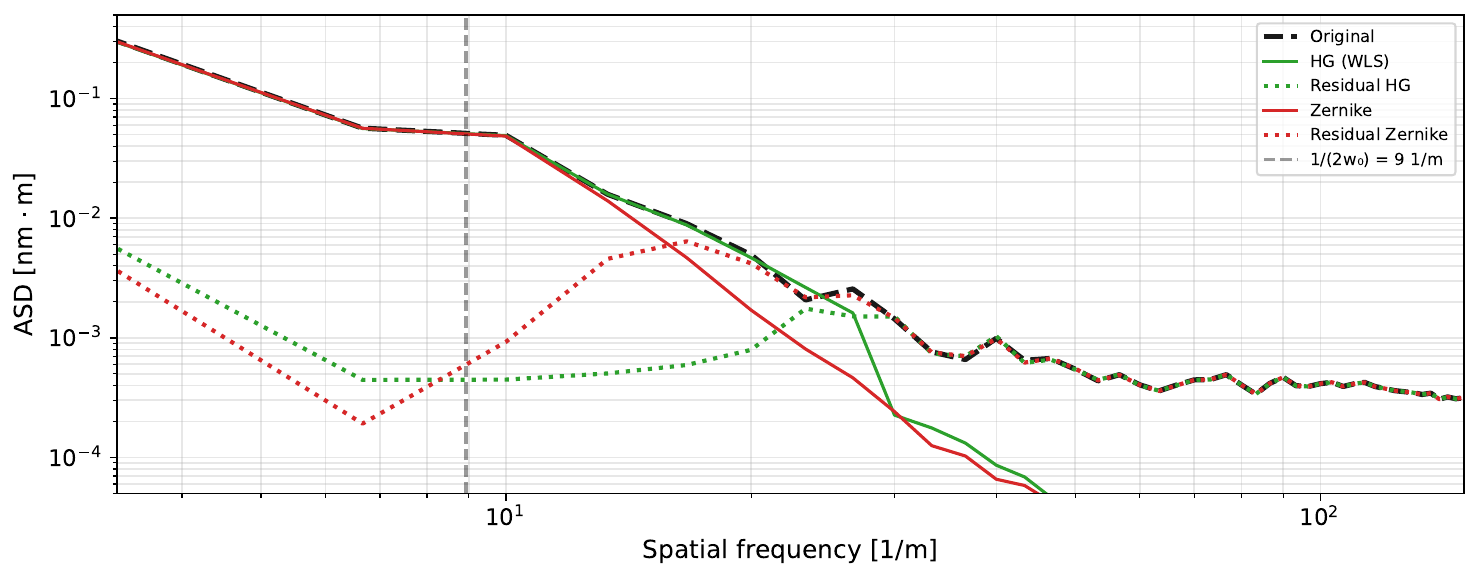}
    \caption{Radially averaged spatial ASD of the Virgo EM02 mirror map and reconstructions at $n_\mathrm{max}=12$. Shown are the original map (black, dashed), HG  reconstruction (green), Zernike reconstruction (red), and their respective residuals (dotted). The vertical dashed line marks the reference spatial-frequency scale $1/(2w_0)$ associated with the HG basis waist.
    }
    \label{fig:psd}
\end{figure*}

Complementary to spatial-domain analysis, Figure~\ref{fig:psd} characterises reconstruction performance in the spatial-frequency domain using a standard FFT-based formulation of surface power spectra; here we use a radially-averaged approach to plot the amplitude spectral density (ASD) as described in~\cite{Bianchi2026} and provided for convenience in Appendix~\ref{app:2DPSD}. 
We further refer to three regions of interest:  
\emph{low} frequencies correspond to large-scale figure variations, \emph{intermediate} frequencies to structures comparable to the beam size, and \emph{high} frequencies to structures substantially smaller than the beam.

The original map provides the reference spectrum, while the Zernike reconstruction provides a baseline for comparison. 
The original has a broadband spectrum with a transition from predominantly large-scale to intermediate spatial structure around $10\,\mathrm{m^{-1}}$, followed by a high-frequency roll-off. 
The Zernike reconstruction progressively loses fidelity at intermediate and high spatial frequencies. 
In contrast, the HG reconstruction is explicitly shaped by the choice of basis parameters. 
The waist $w_0$ sets the characteristic spatial scale of the Gaussian envelope, with $1/(2w_0)$ providing a reference spatial-frequency scale. The weighting width $w_\mathrm{gauss}$ suppresses contributions from the aperture edge, effectively redistributing reconstruction accuracy toward the beam-relevant mid-frequency regime.

This parameter-driven localisation produces a distinct spectral response: the HG reconstruction tracks the original spectrum more faithfully in the intermediate range, whereas the Zernike representation rolls off earlier.
Correspondingly, the HG residual is reduced in this regime, with a broad minimum around the characteristic HG scale, while the Zernike residual is systematically higher, exceeding the HG residual by over an order of magnitude. 
At high spatial frequencies, both reconstructions converge to a common residual floor set by the finite truncation order, where neither basis can represent finer-scale surface structure.

\subsection{Optical coupling performance}

\begin{figure*}[htb]
    \centering
    \includegraphics[width=0.9\textwidth]{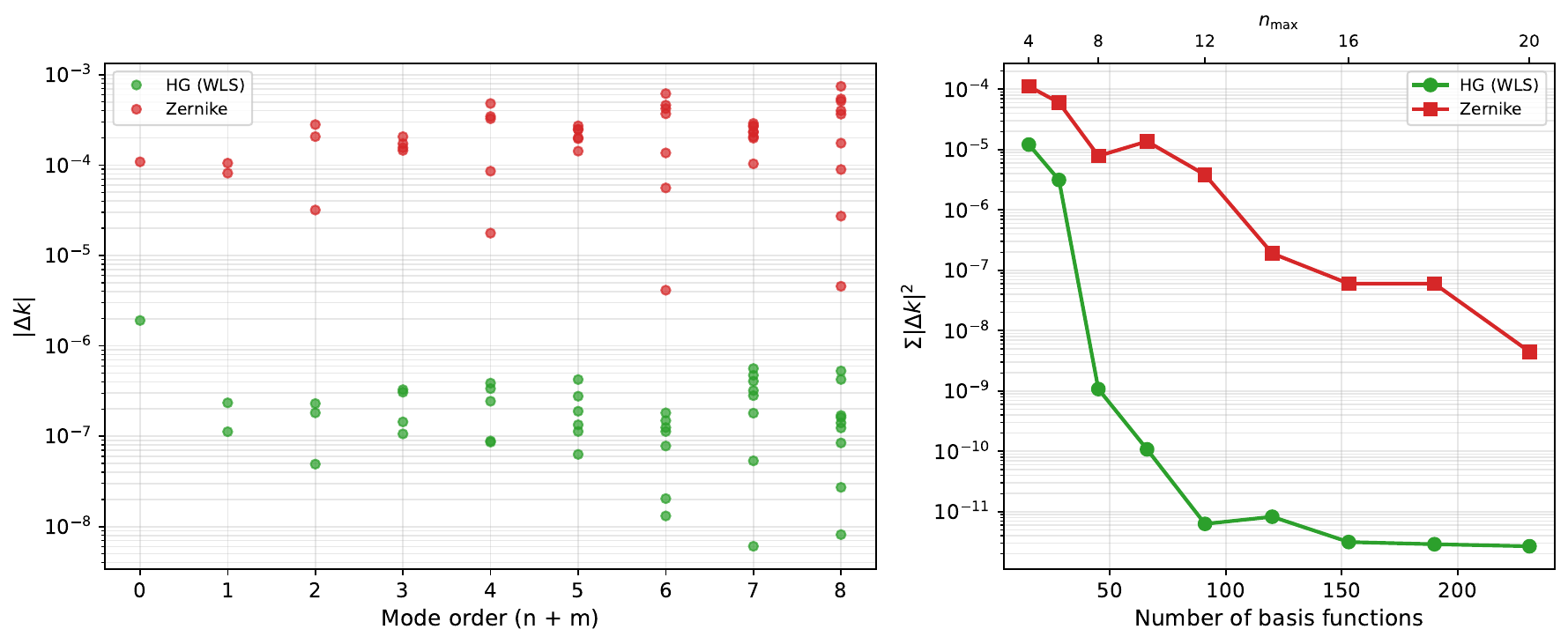}
    \caption{Comparison of optical coupling reconstruction error $|\Delta k|$, as defined in Section~\ref{sec:coupling}, for HG and Zernike bases. 
    Left: mode-resolved coupling error evaluated up to $n_\mathrm{max}^{\mathrm{out}}=8$ for reconstructions with $n_\mathrm{max}=12$, plotted as a function of mode order $n+m$. 
    Right: total coupling error $\Sigma|\Delta k|^2$ for $n_\mathrm{max}^{\mathrm{out}}=8$ as a function of truncation order $n_\mathrm{max}$, or equivalently, the number of basis functions. 
    HG consistently yields lower mode-resolved errors and lower total coupling errors across the truncation orders considered.}
    \label{fig:coupling}
\end{figure*}

The spatial and spectral errors shown above quantify geometric fidelity and enable comparison with previous work. 
However, for Gaussian-beam optical systems such as interferometers, the key quantity is the coupling between the fundamental Gaussian mode and higher-order HG modes induced by surface aberrations.
We therefore calculate the mode-resolved coupling errors $|\Delta k_{nm}|$ and the total coupling error $\Sigma|\Delta k|^2$, defined in Section~\ref{sec:coupling} and evaluated numerically with the HG mode functions provided by \textsc{Finesse}~\cite{finesse3-zenodo}.
We compare  HG and Zernike reconstructions using identical beam parameters, reconstruction truncation order $n_\mathrm{max}$, and coupling truncation order $n_\mathrm{max}^{\mathrm{out}}$.

The left panel of Figure~\ref{fig:coupling} shows mode-resolved coupling errors evaluated up to $n_\mathrm{max}^{\mathrm{out}}=8$ for reconstructions obtained with $n_\mathrm{max}=12$. 
This resolves how reconstruction errors are distributed across modes. 
The HG errors form a relatively tight band across mode order, whereas Zernike errors are broadly distributed with significant scatter and outliers, particularly at intermediate and higher orders. 
This reflects a more uniform reconstruction of optically relevant mode content in the HG case, while the Zernike expansion exhibits mode-dependent variability.

The right panel plots the total coupling error as a function of the number of basis functions (equivalently $n_\mathrm{max}$). 
Both reconstructions improve with increasing dimensionality, but follow markedly different convergence trends. 
The HG reconstruction reaches $\Sigma|\Delta k|^2 \sim 10^{-9}$ already at $n_\mathrm{max} \approx 8$, and saturates near $\sim 10^{-12}$ by $n_\mathrm{max}=12$. 
In contrast, the Zernike reconstruction only approaches $\sim 10^{-9}$–$10^{-8}$ at significantly higher mode counts. 
Consequently, HG achieves accurate optical coupling predictions at substantially lower truncation orders, reducing computational cost.

The improved coupling performance reflects the distinct optimisation criteria of the two representations. 
The optical coupling coefficients weight mirror surface distortions by the Gaussian cavity field and are therefore most sensitive to reconstruction errors within the beam region. 
By matching the HG basis waist to the beam radius and further concentrating the fit through Gaussian-weighted least squares, the HG reconstruction allocates approximation power where it has the greatest optical impact. 
In contrast, the Zernike expansion distributes approximation power uniformly over the full aperture, providing a more balanced global surface description but a less efficient representation of beam-relevant aberrations at fixed truncation order.

The two ingredients of the HG reconstruction contribute differently to this result.
For the EM02 map at $n_\mathrm{max}=12$, an HG fit with uniform weighting gives $\Sigma|\Delta k|^2\approx9\times10^{-7}$, comparable to the Zernike value of $4\times10^{-6}$, whereas a Zernike fit with Gaussian weighting ($w_\mathrm{gauss}=w_b$) gives $\Sigma|\Delta k|^2\approx2\times10^{-10}$, compared with $6\times10^{-12}$ for the HG reconstruction.
The Gaussian weighting matched to the beam therefore provides the larger part of the improvement, as explained in Section~\ref{sec:HGparamselection}.
The HG basis provides a further reduction, and the resulting reconstruction is relatively insensitive to the exact weighting width. In addition, its reconstruction remains close to the measured surface outside the beam region: the residual over the full aperture is 0.8\,nm RMS, compared with 5.5\,nm RMS for the weighted Zernike fit.

Under a Gaussian weighting the Zernike polynomials are no longer orthogonal: their coefficients become interdependent and depend on the truncation order and weighting width, so their direct correspondence to surface aberrations is lost. We therefore use the  conventional, uniformly weighted Zernike fit as the reference throughout this work.
By contrast, the HG coefficients are not used individually to interpret surface aberrations, so Gaussian weighting does not present the same issue there.

\section{Mathematical framework: HG reconstruction and optical coupling}\label{sec:Math}
\subsection{Surface representation and Zernike reconstruction}
The measured mirror surface height map $M(x,y)$ represents nanometre-scale deviations from the ideal spherical surface over a circular aperture of radius $R_{\max}$. 
The measurement domain is therefore defined as 
\begin{equation}
    \mathcal{D} = \{(x,y) \mid \sqrt{x^2+y^2}\leq R_{\max}\}.
\end{equation}
A surface reconstruction approximates $M(x,y)$ as a finite expansion of basis functions, 
\begin{equation}
    M(x,y)\approx \sum_i c_i \phi_i(x,y),
\end{equation}
where the coefficients $c_i$ depend on the chosen basis and fitting procedure. 
Different bases encode different notions of optimality and distribute reconstruction error differently at finite truncation order. 

The standard representation used in optical metrology is based on Zernike
polynomials~\cite{Zernike}, which form a complete orthogonal basis over a unit disk, with  normalised radial coordinate $\rho = r/R_{\max}$ and azimuthal angle $\theta=\arctan(y/x)$. 
The measurement domain $\mathcal{D}$ then maps onto the unit disk on which the $Z_n^m$ are orthogonal.
We use Cartesian coordinates when denoting the Zernike polynomials $Z_n^m(x,y)$, i.e. with $r=\sqrt{x^2+y^2}$, and follow the mathematical definitions provided in~\cite{Tao2020,Bianchi2026} such that the surface reconstruction is expressed as
\begin{equation}\label{eq:M_Zn} 
    M_{\mathrm{Z}}(x,y)
    =
    \sum_{n,m} c_{nm}^{\mathrm Z} Z_n^m(x,y),
\end{equation}
and for a circular aperture with uniform weighting, the continuous projection coefficients are given by
\begin{equation}\label{eq:c_nm}
    c_{nm}^{\mathrm{Z}}
    =
    \frac{
    \iint_{\mathcal D} M(x,y)Z_n^m(x,y)\mathrm{d}x\mathrm{d}y
    }{
    \iint_{\mathcal D} (Z_n^m(x,y))^2\mathrm{d}x\mathrm{d}y
    }.
\end{equation}

In practice, the continuous integrals are evaluated over the sampled mirror map, and the unit disk for Zernike reconstruction is typically scaled to the physical optic radius or another chosen circular region of interest. 
Their orthogonality under a uniform aperture weighting makes them well suited for describing global optical surface properties.

However, the relevant weighting for interferometric applications is not uniform across the aperture. Laser interferometers operate with Gaussian beams, where the optical field amplitude decreases away from the beam centre. Consequently, surface distortions close to the beam region contribute more strongly to mode coupling than distortions near the optic edge. A truncated Zernike expansion, while optimal for the aperture-wide metric, therefore does not necessarily provide the most compact representation of quantities that determine optical performance.

This distinction is especially relevant for semi-random residual surface distortions, where the surface statistics depend on the spatial region over which the reconstruction is optimised. For interferometric modelling, the desired representation is therefore not only a geometrically accurate surface description, but one that efficiently captures the surface components weighted by the optical field. 

\subsection{Hermite-Gauss weighted reconstruction}
The Hermite-Gauss modes are natural basis functions of Gaussian optical systems and contain an intrinsic Gaussian envelope that localises the representation around the beam region. 
We thus explore them as a candidate mirror surface representation matched to the optical field. 
The general formulation of the HG modes is as described in~\cite{LivingRev} and used in~\cite{finesse3-zenodo}.
In this work, the HG functions are evaluated at $z=0$ and used as a surface-reconstruction basis, distinct from the propagated cavity HG modes used to evaluate optical coupling.

The reconstructed surface is expressed as
\begin{equation} \label{eq:mhg}
    M_{\mathrm{HG}}(x,y)
    =
    \sum_{n,m} c_{nm}^{\mathrm{HG}} u_{nm}(x,y),
\end{equation}
where $u_{nm}(x,y)$ are the HG basis functions:
\begin{eqnarray}\label{eq:u_nm_z0}
    u_{nm}(x,y)
    &=&
    \frac{1}{w_0}
    \left(2^{n+m-1}n!m!\pi\right)^{-1/2} \nonumber\\ &&\times
    H_n\left(\frac{\sqrt{2}x}{w_0}\right)
    H_m\left(\frac{\sqrt{2}y}{w_0}\right) \nonumber\\ &&\times
    \exp\left(-\frac{x^2+y^2}{w_0^2}\right),
\end{eqnarray}
with $H_n$ and $H_m$ denoting Hermite polynomials. 
Here, $w_0$ is the transverse scale parameter of the HG Gaussian envelope.

Unlike Zernike polynomials, the HG basis intrinsically emphasises the central region through its Gaussian envelope. 
As a result, finite-order HG expansions allocate more representational power to the region where the optical field is most sensitive to mirror distortions. 
The localisation of the basis can therefore be matched to the interferometer beam radius through the choice of $w_0$. 
In this work, $w_0=w_b$ is adopted due to favourable optical coupling metrics, see Section~\ref{sec:HGparamselection}.

Although the HG basis provides intrinsic localisation, the finite mirror aperture still contains regions with different optical relevance. 
The expansion coefficients are therefore obtained using a weighted least-squares (WLS) procedure, in which a Gaussian weighting function further prioritises the beam-relevant region.  
Collecting the coefficients into the vector $\mathbf{c}^{\mathrm{HG}}=\{c_{nm}^{\mathrm{HG}}\}$, the fit selects the coefficient set that minimises the weighted squared residual between the map and its reconstruction:
\begin{equation}\label{eq:wls_residual}
    \mathbf{c}^{\mathrm{HG}}
    =
    \underset{\mathbf{c}}{\mathrm{argmin}}
    \sum_{x,y}
    W(x,y)
    \left[
    M(x,y)
    -
    \sum_{n,m}c_{nm}^{\mathrm{HG}}u_{nm}(x,y)
    \right]^2,
\end{equation}
where
\begin{equation}
    W(x,y)
    =
    \exp\left(-\frac{2(x^2+y^2)}{w_{\mathrm{gauss}}^2}\right).
\end{equation}

In practice, the coefficients are obtained by solving the corresponding weighted normal equations.

\subsection{Optical coupling metrics}
\label{sec:coupling}
The optical impact of a mirror surface distortion is evaluated  by considering a  fundamental Gaussian beam incident upon the mirror, and evaluating the coupling of the reflected field into higher order HG modes in the same basis. 
Following the standard mode-overlap formulation~\cite{LivingRev} (Sec.\,11.3), the coupling coefficients are defined as
\begin{equation} \label{eq:knm}
    k_{nm}
    =
    \iint
    u_{nm}^{*}(x,y)
    u_{00}(x,y)
    \exp\left(i\frac{4\pi}{\lambda}M(x,y)\right)
    \mathrm{d}x\mathrm{d}y ,
\end{equation}
where $u_{00}$ is the incident mode and $u_{nm}$ are the higher-order optical modes, evaluated using the beam parameter $w_b = 56\,\mathrm{mm}$; $M(x,y)$ is the mirror surface height deviation; and $\lambda$ is the optical wavelength. 
The integral is evaluated over the full rectangular measurement grid. Outside the aperture $\mathcal{D}$, the surface height is set to zero for the measured map and for both reconstructions, and no aperture is applied to the beam. The beam therefore still contributes to the integral outside the mirror aperture, but without acquiring any additional phase from the mirror surface. The coefficients consequently describe the effect of the surface distortion only and do not include clipping of the beam at the mirror edge.

The coefficient $k_{00}$ represents the retained fundamental mode amplitude, while the power coupled into higher-order modes is given by
\begin{equation}
    P_{\mathrm{HOM}} = 1-|k_{00}|^2.
\end{equation}

For numerical evaluation via \textsc{Finesse}, the coupling coefficients are calculated over a finite set of output modes,
\begin{equation}
    \mathcal{K}
    =
    \{(n,m)\,|\,n+m\leq n_{\mathrm{max}}^{\mathrm{out}}\},
\end{equation}
where $n_{\mathrm{max}}^{\mathrm{out}}$ denotes the maximum mode order included in the optical coupling calculation. 
This truncation is independent of the reconstruction order $n_{\mathrm{max}}$ used for the surface representation. 
All results in this work use $n_{\mathrm{max}}^{\mathrm{out}}=8$; the relation between $n_{\mathrm{max}}^{\mathrm{out}}$ and the choice of $n_{\mathrm{max}}$ is discussed in Section~\ref{sec:nmax}.
The resulting finite set of coefficients is denoted $k \equiv \{k_{nm}\}_{(n,m)\in\mathcal{K}}$. 

To quantify reconstruction accuracy in terms of optical impact, the coupling coefficients obtained from reconstructed surfaces are compared with those from the original measured map, denoted $k^{\mathrm{ref}}$. 
The total coupling error is defined as
\begin{equation}
    \Sigma |\Delta k|^2
    =
    \sum_{(n,m)\in\mathcal{K}}
    \left|k_{nm}-k^{\mathrm{ref}}_{nm}\right|^2,
\end{equation}
with the corresponding mode-resolved errors given by
\begin{equation}
    |\Delta k_{nm}|
    =
    |k_{nm}-k^{\mathrm{ref}}_{nm}|.
\end{equation}

\begin{figure*}[htb]
    \centering
    \includegraphics[width=0.8\textwidth]{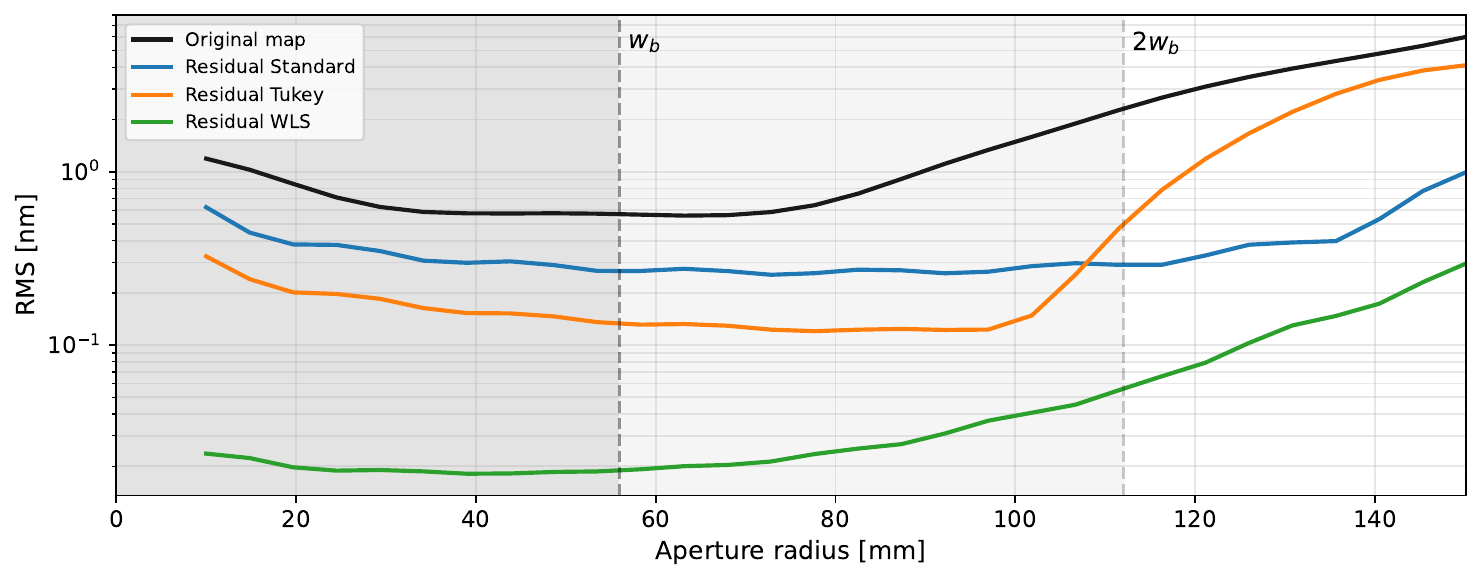}
    \caption{Residual RMS as a function of aperture radius for the three HG localisation strategies at $n_\mathrm{max}=12$, computed over disks of increasing radius. Shown are the original map (black) and the residuals of the standard projection (blue), the Tukey-windowed projection (orange), and Gaussian-weighted least squares (WLS, green). Residual maps are low-pass filtered ($f_{\max}=50\ \mathrm{m^{-1}}$) prior to evaluation, as in Figure~\ref{fig:rms_vs_radius}, and the vertical dashed lines mark $w_b$ and $2w_b$.}
    \label{fig:tukeyvsWLS}
\end{figure*}

\section{Method validation and parameter selection} \label{sec:params}
\label{sec:validation}
This section motivates the design choices underlying the HG reconstruction and
evaluates their robustness. 
We first compare alternative localisation strategies, then determine the optimal HG parameters, assess their dependence on truncation order, and finally test the resulting prescription across multiple mirror maps.

\begin{figure*}[htb]
    \centering
    \includegraphics[width=0.9\textwidth]{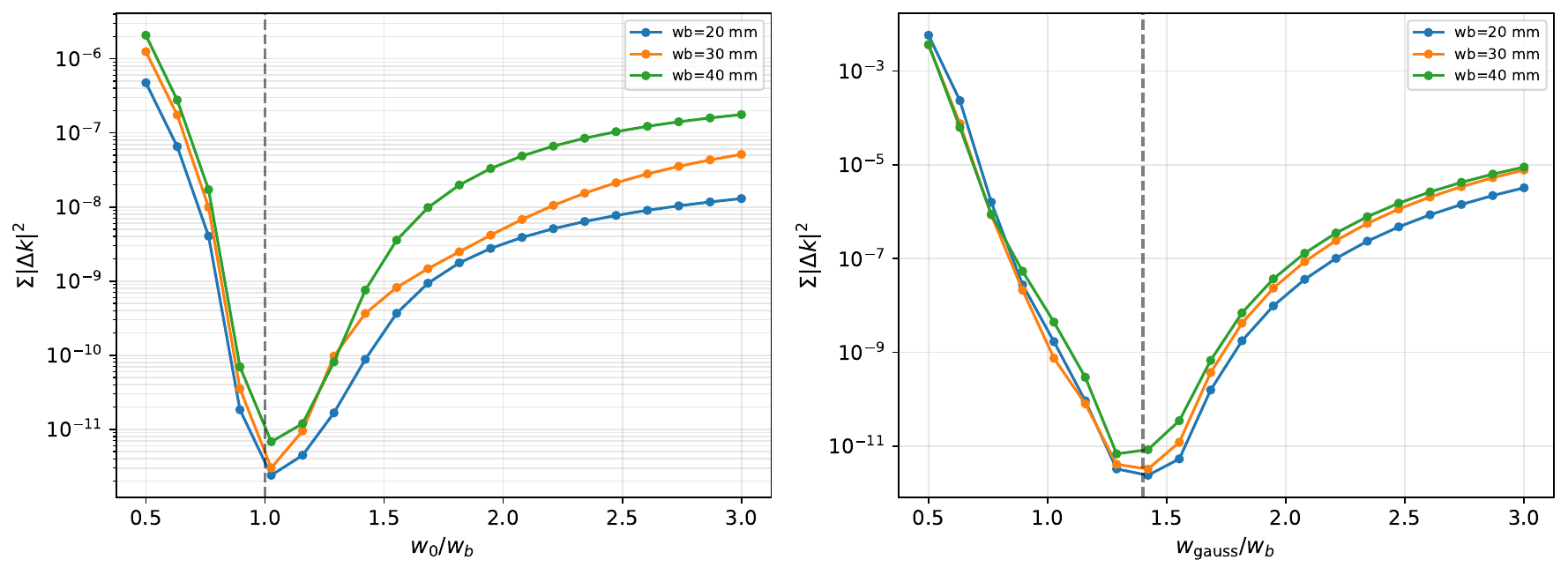}
    \caption{Total coupling error $\Sigma|\Delta k|^2$ ($n_\mathrm{max}^{\mathrm{out}}=8$) as a function of HG basis parameters $w_0/w_b$ and $w_\mathrm{gauss}/w_b$ at fixed $n_\mathrm{max}=12$ and $R=150\,\mathrm{mm}$. The error landscape has a sharp minimum at $w_0/w_b \approx 1$, while the dependence on $w_\mathrm{gauss}$ is significantly broader with a shallow optimum around $w_\mathrm{gauss}/w_b \approx 1.3$–$1.5$.}
    \label{fig:scan_curves}
\end{figure*}

\begin{figure*}[htb]
    \centering
    \includegraphics[width=0.8\textwidth]{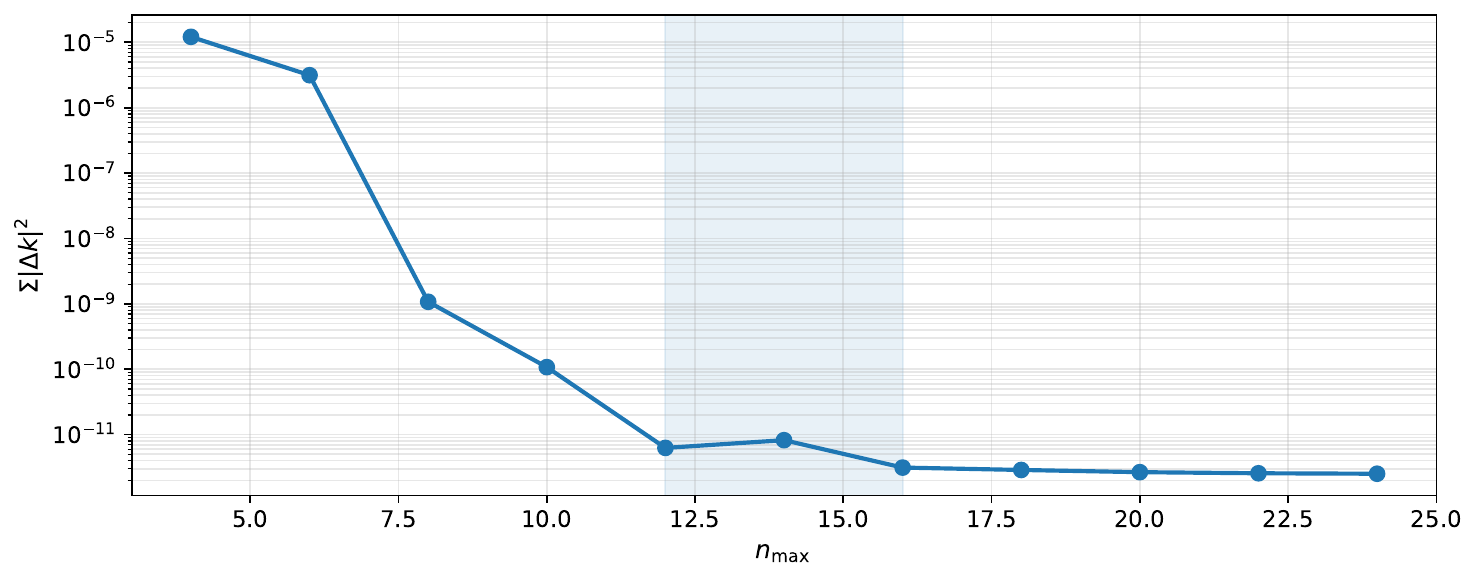}
    \caption{Total coupling error $\Sigma|\Delta k|^2$ ($n_\mathrm{max}^{\mathrm{out}}=8$) as a function of truncation order $n_\mathrm{max}$ for the HG reconstruction using the recipe parameters $w_0=w_b$ and $w_\mathrm{gauss}=1.4\,w_b$. The coupling error decreases rapidly with increasing basis size before approaching a plateau, suggesting that the optically relevant surface structure is captured at relatively low truncation order.}
    \label{fig:nmax_money_plot}
\end{figure*}

\subsection{Choice of localisation strategy}
%
We investigated three strategies for reducing the influence of the peripheral, optically less-relevant part of the aperture on the fit to obtain the HG coefficients. 
Figure~\ref{fig:tukeyvsWLS} compares them by plotting the residual RMS as a function of aperture radius, using the same low-pass-filtered residual metric as Figure~\ref{fig:rms_vs_radius}, but restricted to the HG variants. 

The simplest reconstruction is a direct projection of the measured map onto the HG basis (``standard'' in Figure~\ref{fig:tukeyvsWLS}), which weights every pixel of the aperture equally and therefore allows edge structure to contaminate the fit within the beam region. 
A first improvement is to apply a window to the input map data before projection, for example with a Tukey window: this suppresses the contribution of the outer aperture, but does so by altering the measured data prior to decomposition.
A more effective approach is to weight the squared fit residual by the Gaussian beam profile $W(x,y)$, as in the WLS reconstruction defined above. This concentrates the reconstruction accuracy in the beam region while leaving the measured surface unaltered. 

Each successive strategy further reduces the residual within the beam region: the Tukey window improves on the standard projection, and Gaussian-weighted least squares improves further, reaching a residual more than an order of magnitude below the standard projection. 
Because the improvement obtained with Gaussian-weighted least squares has been shown to be significant and consistent, we have adopted it as the default HG reconstruction throughout this work. 

\subsection{Selection of HG parameters}\label{sec:HGparamselection}
%

Figure~\ref{fig:scan_curves} summarizes the sensitivity of the HG reconstruction to the choice of basis waist $w_0$ and weighting width $w_\mathrm{gauss}$, expressed in units of $w_b$. 
The analysis is performed at fixed aperture radius $R=150$ mm and truncation order $n_\mathrm{max} = 12$. 
In both cases the total coupling error $\Sigma|\Delta k|^2$ is used as the performance metric.

The error has a well-defined minimum near $w_0/w_b \approx 1$ in all cases. 
The HG basis is optimally conditioned when its intrinsic Gaussian envelope matches the optical field envelope. 
When the HG envelope is either too narrow or too broad relative to the optical field, power is redistributed into higher-order modes. 
Even modest deviations from the optimum produce a rapid increase in coupling error. 

The dependence on $w_\mathrm{gauss}$ is broader but similarly well-behaved. 
All cases have a shallow and stable minimum in the range $1.3 \lesssim w_\mathrm{gauss}/w_b \lesssim 1.5$. 
The location of this minimum follows from the coupling integral (Equation~\ref{eq:knm}).
To first order in $4\pi M/\lambda$, the coupling error of mode $(n,m)$ is proportional to the overlap integral of the fit residual with $u_{nm}^*u_{00}$. This product is a polynomial of total order $n+m$, multiplied by $\exp(-2r^2/w_b^2)$, where $r^2=x^2+y^2$.
The weighted least-squares fit makes the residual  (Equation~\ref{eq:wls_residual}) orthogonal to the functions $W u_{nm}$ for $n+m\leq n_\mathrm{max}$. These functions are polynomials up to order $n_\mathrm{max}$, multiplied by $\exp(-r^2/w_0^2-2r^2/w_\mathrm{gauss}^2)$.
The Gaussian envelopes of the two sets of functions coincide when
\begin{equation}
    \frac{1}{w_0^2}+\frac{2}{w_\mathrm{gauss}^2}=\frac{2}{w_b^2},
\end{equation}
which, for $w_0=w_b$, gives $w_\mathrm{gauss}=\sqrt{2}\,w_b\approx1.4\,w_b$.  Under these conditions, the functions governing the first-order coupling error and those to which the fit residual is orthogonal span the same function space. 
The first-order coupling error therefore vanishes for all output modes with $n+m\leq n_\mathrm{max}$, and the remaining error is of second order in $4\pi M/\lambda$.
Among the combinations satisfying this condition that we tested for the EM02 map, $w_0=w_b$ gave the lowest remaining error.
Unlike the dependence on $w_0$, however, the error landscape is flat enough that performance is insensitive to moderate mis-specification.

Crucially, the optimal values of both parameters remain nearly invariant across beam sizes, with only weak variation in absolute error magnitude. 
This supports the proposed recipe ($w_0=w_b$, $w_\mathrm{gauss}\simeq1.4w_b$) as a universal operating point for HG reconstruction.

\subsection{Dependence on truncation order}
\label{sec:nmax}

\begin{figure*}[htb]
    \centering
    \includegraphics[width=0.9\textwidth]{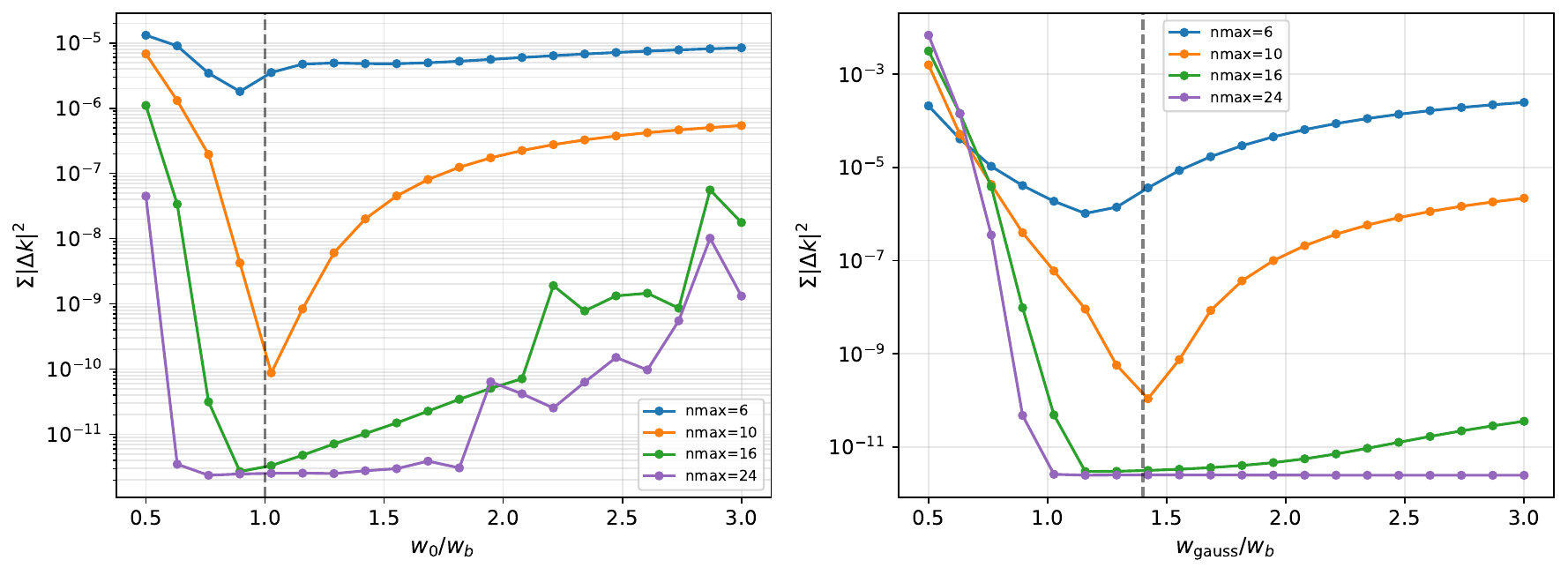}
    \caption{Total coupling error $\Sigma|\Delta k|^2$ ($n_\mathrm{max}^{\mathrm{out}}=8$) as a function of the HG parameters $w_0/w_b$ and $w_\mathrm{gauss}/w_b$ for representative truncation orders $n_\mathrm{max}=6,10,16,$ and $24$. Increasing $n_\mathrm{max}$ reduces the overall coupling error while leaving the optimal parameter values nearly unchanged, with minima remaining close to $w_0/w_b\simeq1$ and $w_\mathrm{gauss}/w_b\simeq1.4$.}
    \label{fig:nmax_scan_curves}
\end{figure*}

Figure~\ref{fig:nmax_money_plot} plots the total coupling error $\Sigma|\Delta k|^2$ as a function of truncation order $n_\mathrm{max}$ for the HG reconstruction with fixed recipe parameters ($w_0=w_b$, $w_\mathrm{gauss}=1.4\,w_b$). 
The coupling error decreases rapidly with increasing basis size before reaching a plateau. 
%
The largest reduction occurs at $n_\mathrm{max}=8$, where the truncation order reaches the highest output mode order included in the coupling calculation. From this order onwards, the first-order coupling error vanishes for all output modes considered (Section~\ref{sec:HGparamselection}).
The truncation order should therefore be chosen at least equal to the highest output mode order of interest, $n_\mathrm{max}\geq n_\mathrm{max}^{\mathrm{out}}$.
Increasing $n_\mathrm{max}$ by a further two to four orders reduces the remaining error by another one to two orders of magnitude, while beyond $n_\mathrm{max}\approx14$ only minor corrections are obtained at increased computational cost.
For output modes of order above $n_\mathrm{max}$, the coupling error of the HG reconstruction is larger, but for the maps studied here it remains below 10\,\% of the power coupled into those modes (tested up to order 16).

To assess whether this convergence behaviour affects the parameter prescription, Figure~\ref{fig:nmax_scan_curves} repeats the $(w_0, w_\mathrm{gauss})$ scans for representative truncation orders ($n_\mathrm{max}=6,10,16,24$). 
In all cases, the coupling error has a well-defined minimum close to $w_0/w_b \simeq 1$ and $w_\mathrm{gauss}/w_b \simeq 1.4$. Increasing $n_\mathrm{max}$
reduces the absolute error by several orders of magnitude while leaving
the location of the optimum essentially unchanged.  
At the highest truncation orders, small shifts of the minimum towards slightly lower $w_0$ and $w_\mathrm{gauss}$ are observed. However, these shifts occur within a flat error basin and have a negligible effect on the minimum coupling error.

Overall, the optimal parameter values remain nearly unchanged across the truncation orders considered. This supports the use of a fixed prescription ($w_0=w_b$, $w_\mathrm{gauss}=1.4\,w_b$) over the range of truncation orders relevant for practical reconstruction. 

\subsection{Generality across optical systems}
\begin{figure}[htb]
    \centering
    \includegraphics[width=\columnwidth]{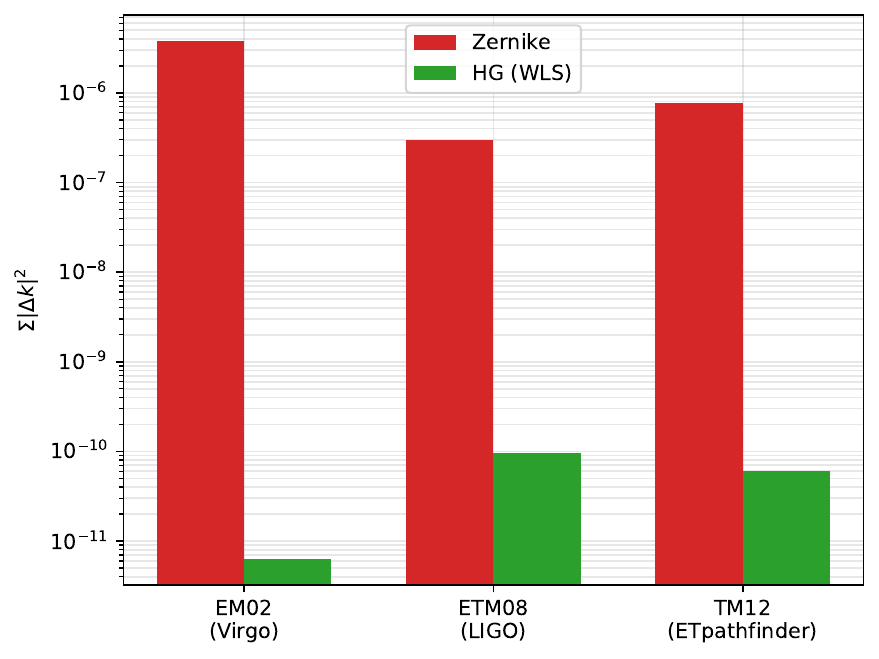}
    \caption{Total optical coupling error $\Sigma|\Delta k|^2$ ($n_\mathrm{max}^{\mathrm{out}}=8$) for Zernike and HG reconstructions across three independent mirror maps: Virgo EM02, LIGO ETM08, and ETpathfinder TM12. The comparison uses the same reconstruction parameters for all three maps.}
    \label{fig:multi_map}
\end{figure}

To assess transferability, in Figure~\ref{fig:multi_map} the HG and Zernike representations are evaluated on three independent mirror maps: Virgo EM02, LIGO ETM08, and ETpathfinder TM12. 
Their aperture and beam parameters are summarised in Table~\ref{tab}. 
The same configuration ($n_\mathrm{max}=12$, $w_0=w_b$, $w_\mathrm{gauss}=1.4w_b$) is used for all three cases without per-system tuning. 

For EM02, the beam radius corresponds to the Virgo design value. For ETM08 and TM12, it is set to $R/2.5$, and the TM12 map is restricted to its central zone of 20 mm radius. 
These values are chosen for this test and are not the beam sizes of the respective detectors.

\begin{table}[h]
    \centering
    \begin{tabular}{lcccc}
    \toprule
    Mirror & Facility & $R$ & $w_b$ & $w_b/R$ \\
    \midrule
    EM02 & Virgo & 150 mm & 56.0 mm & 0.37 \\
    ETM08 & LIGO & 145 mm & 58.1 mm & 0.40 \\
    TM12 & ETpathfinder & 20 mm & 8.0 mm & 0.40 \\
    \bottomrule
    \end{tabular}
    \caption{Aperture and beam parameters of the mirror maps used for multi-map validation. $R$ denotes the circular aperture radius. The ratio $w_b/R$ indicates the relative extent of the optical beam within the mirror aperture.}
    \label{tab}
\end{table}

Across all three maps, HG consistently outperforms the Zernike expansion by 3-5 orders of magnitude in total coupling error $\Sigma|\Delta k|^2$. 
This improvement persists for substantially different aperture and beam-size scales, supporting the robustness of the HG formulation across optical configurations.

\section{Conclusions and outlook}
We have presented an HG representation of optical surface maps in which expansion coefficients are determined using a Gaussian-weighted least-squares procedure. 
Unlike conventional Zernike fitting with uniform weighting, which distributes approximation power over the full mirror aperture, the proposed method concentrates reconstruction accuracy within the region sampled by the optical field. 
This directly aligns the surface representation with the physical quantity of interest in interferometric simulations: the mode coupling generated by mirror surface distortions. 

Comparison with conventional Zernike reconstructions using uniform weighting at identical truncation order demonstrates that the combination of the HG basis and Gaussian-weighted fitting leads to substantially improved optical fidelity. 
While both approaches provide comparable descriptions of the large-scale surface figure, the HG reconstruction reproduces beam-relevant structure considerably more accurately. 
Within the beam region, residual RMS errors are reduced by approximately a factor of seven, intermediate spatial frequencies are represented more faithfully, and the resulting optical coupling coefficients converge substantially faster with basis size. 
At fixed model complexity, the HG representation reduces total coupling error by up to five orders of magnitude relative to the corresponding Zernike expansion.

The larger part of this reduction is provided by the weighting: with $w_0=w_b$ and $w_\mathrm{gauss}=\sqrt{2}\,w_b$, the first-order coupling error vanishes for all output modes up to the truncation order. A Zernike fit with Gaussian weighting matched to the beam recovers a large part of the reduction.
The HG basis provides a further reduction, insensitivity to the exact weighting width, and a reconstruction that remains close to the measured surface outside the beam region.

The two representations thus serve different purposes: conventional Zernike fitting with uniform weighting provides independent coefficients that quantify surface aberrations over the full aperture. This interpretation is lost when the fit is weighted, whereas the weighted HG reconstruction is designed to reproduce the effect of the surface on the reflected beam.
The individual HG coefficients do not correspond to single aberrations or to single coupling coefficients.

A second outcome of this work is the identification of a simple and robust parameter prescription. 
Systematic scans over HG basis waist, Gaussian weighting width, truncation order, and multiple independent mirror maps show that the reconstruction is fully characterised by the optical beam radius through $w_0=w_b$ and $w_\mathrm{gauss}=1.4w_b$, without requiring per-map optimisation. 
The optimal parameter values remain essentially invariant across different optics and reconstruction orders, providing a practical recipe for routine implementation. 

More broadly, these results demonstrate that, for predicting optical mode coupling, a basis and fitting procedure matched to the region illuminated by the beam provide a substantially more efficient description than one optimised for the full aperture.
The improvement is particularly relevant for precision optical simulations in which computational cost scales rapidly with the number of retained modes, including analyses of higher-order mode content, optical loss, and parametric effects in advanced interferometers.

Future work will focus on integrating the HG representation into full interferometer simulation frameworks, where the reduced coupling error is expected to translate directly into improved predictive accuracy and lower computational cost. 
The approach is also readily extensible to other Gaussian-beam optical systems beyond gravitational-wave detectors, suggesting a general framework for beam-matched representations of measured optical surfaces. 

\section*{Acknowledgements}
The authors would like to thank J. van Heijningen for his support and J. Degallaix for useful discussions.
F.~A.~Feldmann gratefully acknowledges Delft University of Technology for facilitating the individual research project undertaken as part of the BSc Applied Physics programme.
We thank the Laboratoire des Matériaux Avancés, the LIGO Scientific Collaboration, and the ETpathfinder project for providing the Virgo, LIGO and ETpathfinder mirror data used in this study respectively. 

The authors gratefully acknowledge the Italian Istituto Nazionale di Fisica Nucleare (INFN),  
the French Centre National de la Recherche Scientifique (CNRS) and
the Netherlands Organization for Scientific Research (NWO), 
for the construction and operation of the Virgo detector
and the creation and support of the EGO consortium.
The authors also gratefully acknowledge research support from these agencies as well as by 
the Spanish  Agencia Estatal de Investigaci\'on, 
the Consellera d'Innovaci\'o, Universitats, Ci\`encia i Societat Digital de la Generalitat Valenciana and
the CERCA Programme Generalitat de Catalunya, Spain,
the National Science Centre of Poland and the European Union – European Regional Development Fund; Foundation for Polish Science (FNP),
the Hungarian Scientific Research Fund (OTKA),
the French Lyon Institute of Origins (LIO),
the Belgian Fonds de la Recherche Scientifique (FRS-FNRS), 
Actions de Recherche Concertées (ARC) and
Fonds Wetenschappelijk Onderzoek – Vlaanderen (FWO), Belgium,
the European Commission.
This material is based upon work supported by NSF’s LIGO Laboratory, which
is a major facility fully funded by the National Science Foundation. LIGO
was constructed by the California Institute of Technology and Massachusetts
Institute of Technology with funding from the National Science Foundation, and
operates under Cooperative Agreement PHY–1764464. Advanced LIGO was built
under grant No. PHY–0823459.
The ETpathfinder project in Maastricht is funded by Interreg Vlaanderen-Nederland, the province of Dutch Limburg, the province of Antwerp, the Flemish Government, the province of North Brabant, the Smart Hub Flemish Brabant, the Dutch Ministry of Economic Affairs, the Dutch Ministry of Education, Culture and Science, and by own funding of the involved partners. 
In addition the ETpathfinder team acknowledges support from the European Research Council (ERC), the Dutch Research Council (NWO), the Research Foundation Flanders (FWO), the German Research Foundation (DFG), Spanish MICINN, the CERCA program of the Generalitat de Catalunya and the Dutch National Growth Fund (NGF).
The authors gratefully acknowledge the support of the NSF, STFC, INFN, CNRS and Nikhef for provision of computational resources.

This publication is part of the project “Smoothing the Optical Bumps in the Road for Future Gravitational-Wave Detectors”, led by A.~C.~Green, with project number VI.Veni.212.047, which is financed by the Dutch Research Council (NWO), and the authors are further supported by the NWO XL project "Enabling Einstein Telescope", file number OCENW.XL.23.106. 

\vspace{1cm}
\bibliography{references} 

\begin{thebibliography}{49}%
\makeatletter
\providecommand \@ifxundefined [1]{%
 \@ifx{#1\undefined}
}%
\providecommand \@ifnum [1]{%
 \ifnum #1\expandafter \@firstoftwo
 \else \expandafter \@secondoftwo
 \fi
}%
\providecommand \@ifx [1]{%
 \ifx #1\expandafter \@firstoftwo
 \else \expandafter \@secondoftwo
 \fi
}%
\providecommand \natexlab [1]{#1}%
\providecommand \enquote  [1]{``#1''}%
\providecommand \bibnamefont  [1]{#1}%
\providecommand \bibfnamefont [1]{#1}%
\providecommand \citenamefont [1]{#1}%
\providecommand \href@noop [0]{\@secondoftwo}%
\providecommand \href [0]{\begingroup \@sanitize@url \@href}%
\providecommand \@href[1]{\@@startlink{#1}\@@href}%
\providecommand \@@href[1]{\endgroup#1\@@endlink}%
\providecommand \@sanitize@url [0]{\catcode `\\12\catcode `\$12\catcode
  `\&12\catcode `\#12\catcode `\^12\catcode `\_12\catcode `\%12\relax}%
\providecommand \@@startlink[1]{}%
\providecommand \@@endlink[0]{}%
\providecommand \url  [0]{\begingroup\@sanitize@url \@url }%
\providecommand \@url [1]{\endgroup\@href {#1}{\urlprefix }}%
\providecommand \urlprefix  [0]{URL }%
\providecommand \Eprint [0]{\href }%
\providecommand \doibase [0]{https://doi.org/}%
\providecommand \selectlanguage [0]{\@gobble}%
\providecommand \bibinfo  [0]{\@secondoftwo}%
\providecommand \bibfield  [0]{\@secondoftwo}%
\providecommand \translation [1]{[#1]}%
\providecommand \BibitemOpen [0]{}%
\providecommand \bibitemStop [0]{}%
\providecommand \bibitemNoStop [0]{.\EOS\space}%
\providecommand \EOS [0]{\spacefactor3000\relax}%
\providecommand \BibitemShut  [1]{\csname bibitem#1\endcsname}%
\let\auto@bib@innerbib\@empty
\bibitem [{\citenamefont {Jaffe}\ \emph {et~al.}(2021)\citenamefont {Jaffe},
  \citenamefont {Palm}, \citenamefont {Baum}, \citenamefont {Taneja},\ and\
  \citenamefont {Simon}}]{jaffe2021aberrated}%
  \BibitemOpen
  \bibfield  {author} {\bibinfo {author} {\bibfnamefont {M.}~\bibnamefont
  {Jaffe}}, \bibinfo {author} {\bibfnamefont {L.}~\bibnamefont {Palm}},
  \bibinfo {author} {\bibfnamefont {C.}~\bibnamefont {Baum}}, \bibinfo {author}
  {\bibfnamefont {L.}~\bibnamefont {Taneja}},\ and\ \bibinfo {author}
  {\bibfnamefont {J.}~\bibnamefont {Simon}},\ }\bibfield  {title} {\bibinfo
  {title} {Aberrated optical cavities},\ }\href@noop {} {\bibfield  {journal}
  {\bibinfo  {journal} {Phys. Rev. A}\ }\textbf {\bibinfo {volume} {104}},\
  \bibinfo {pages} {013524} (\bibinfo {year} {2021})}\BibitemShut {NoStop}%
\bibitem [{\citenamefont {Cao}\ \emph {et~al.}(2025)\citenamefont {Cao},
  \citenamefont {Wang}, \citenamefont {Freise}, \citenamefont {Brown},\ and\
  \citenamefont {Zhu}}]{photonics12070670}%
  \BibitemOpen
  \bibfield  {author} {\bibinfo {author} {\bibfnamefont {M.}~\bibnamefont
  {Cao}}, \bibinfo {author} {\bibfnamefont {H.}~\bibnamefont {Wang}}, \bibinfo
  {author} {\bibfnamefont {A.}~\bibnamefont {Freise}}, \bibinfo {author}
  {\bibfnamefont {D.}~\bibnamefont {Brown}},\ and\ \bibinfo {author}
  {\bibfnamefont {Z.-H.}\ \bibnamefont {Zhu}},\ }\bibfield  {title} {\bibinfo
  {title} {Modal mode simulation of near-unstable cavities with realistic
  mirror maps},\ }\href {https://doi.org/10.3390/photonics12070670} {\bibfield
  {journal} {\bibinfo  {journal} {Photonics}\ }\textbf {\bibinfo {volume}
  {12}},\ \bibinfo {pages} {670} (\bibinfo {year} {2025})}\BibitemShut
  {NoStop}%
\bibitem [{\citenamefont {Benedikter}\ \emph {et~al.}(2015)\citenamefont
  {Benedikter}, \citenamefont {Hümmer}, \citenamefont {Mader}, \citenamefont
  {Schlederer}, \citenamefont {Reichel}, \citenamefont {Hänsch},\ and\
  \citenamefont {Hunger}}]{Benedikter_2015}%
  \BibitemOpen
  \bibfield  {author} {\bibinfo {author} {\bibfnamefont {J.}~\bibnamefont
  {Benedikter}}, \bibinfo {author} {\bibfnamefont {T.}~\bibnamefont {Hümmer}},
  \bibinfo {author} {\bibfnamefont {M.}~\bibnamefont {Mader}}, \bibinfo
  {author} {\bibfnamefont {B.}~\bibnamefont {Schlederer}}, \bibinfo {author}
  {\bibfnamefont {J.}~\bibnamefont {Reichel}}, \bibinfo {author} {\bibfnamefont
  {T.~W.}\ \bibnamefont {Hänsch}},\ and\ \bibinfo {author} {\bibfnamefont
  {D.}~\bibnamefont {Hunger}},\ }\bibfield  {title} {\bibinfo {title}
  {Transverse-mode coupling and diffraction loss in tunable {Fabry–Pérot}
  microcavities},\ }\href {https://doi.org/10.1088/1367-2630/17/5/053051}
  {\bibfield  {journal} {\bibinfo  {journal} {New J. Phys.}\ }\textbf {\bibinfo
  {volume} {17}},\ \bibinfo {pages} {053051} (\bibinfo {year}
  {2015})}\BibitemShut {NoStop}%
\bibitem [{\citenamefont {Kogelnik}\ and\ \citenamefont
  {Li}(1966)}]{Kogelnik:66}%
  \BibitemOpen
  \bibfield  {author} {\bibinfo {author} {\bibfnamefont {H.}~\bibnamefont
  {Kogelnik}}\ and\ \bibinfo {author} {\bibfnamefont {T.}~\bibnamefont {Li}},\
  }\bibfield  {title} {\bibinfo {title} {Laser beams and resonators},\ }\href
  {https://doi.org/10.1364/AO.5.001550} {\bibfield  {journal} {\bibinfo
  {journal} {Appl. Opt.}\ }\textbf {\bibinfo {volume} {5}},\ \bibinfo {pages}
  {1550} (\bibinfo {year} {1966})}\BibitemShut {NoStop}%
\bibitem [{\citenamefont {Bond}\ \emph {et~al.}(2012)\citenamefont {Bond},
  \citenamefont {Fulda}, \citenamefont {Carbone}, \citenamefont {Kokeyama},\
  and\ \citenamefont {Freise}}]{Bond_2012}%
  \BibitemOpen
  \bibfield  {author} {\bibinfo {author} {\bibfnamefont {C.}~\bibnamefont
  {Bond}}, \bibinfo {author} {\bibfnamefont {P.}~\bibnamefont {Fulda}},
  \bibinfo {author} {\bibfnamefont {L.}~\bibnamefont {Carbone}}, \bibinfo
  {author} {\bibfnamefont {K.}~\bibnamefont {Kokeyama}},\ and\ \bibinfo
  {author} {\bibfnamefont {A.}~\bibnamefont {Freise}},\ }\bibfield  {title}
  {\bibinfo {title} {The effect of mirror surface distortions on higher order
  {Laguerre-Gauss} modes},\ }\href
  {https://doi.org/10.1088/1742-6596/363/1/012005} {\bibfield  {journal}
  {\bibinfo  {journal} {J. Phys.: Conf. Ser.}\ }\textbf {\bibinfo {volume}
  {363}},\ \bibinfo {pages} {012005} (\bibinfo {year} {2012})}\BibitemShut
  {NoStop}%
\bibitem [{\citenamefont {Straniero}\ \emph {et~al.}(2015)\citenamefont
  {Straniero}, \citenamefont {Degallaix}, \citenamefont {Flaminio},
  \citenamefont {Pinard},\ and\ \citenamefont {Cagnoli}}]{Straniero:15}%
  \BibitemOpen
  \bibfield  {author} {\bibinfo {author} {\bibfnamefont {N.}~\bibnamefont
  {Straniero}}, \bibinfo {author} {\bibfnamefont {J.}~\bibnamefont
  {Degallaix}}, \bibinfo {author} {\bibfnamefont {R.}~\bibnamefont {Flaminio}},
  \bibinfo {author} {\bibfnamefont {L.}~\bibnamefont {Pinard}},\ and\ \bibinfo
  {author} {\bibfnamefont {G.}~\bibnamefont {Cagnoli}},\ }\bibfield  {title}
  {\bibinfo {title} {Realistic loss estimation due to the mirror surfaces in a
  10 meters-long high finesse {Fabry-Perot} filter-cavity},\ }\href
  {https://doi.org/10.1364/OE.23.021455} {\bibfield  {journal} {\bibinfo
  {journal} {Opt. Express}\ }\textbf {\bibinfo {volume} {23}},\ \bibinfo
  {pages} {21455} (\bibinfo {year} {2015})}\BibitemShut {NoStop}%
\bibitem [{\citenamefont {Goodwin}\ and\ \citenamefont
  {Wyant}(2006)}]{Zernike}%
  \BibitemOpen
  \bibfield  {author} {\bibinfo {author} {\bibfnamefont {E.~P.}\ \bibnamefont
  {Goodwin}}\ and\ \bibinfo {author} {\bibfnamefont {J.~C.}\ \bibnamefont
  {Wyant}},\ }\href
  {https://spie.org/publications/spie-publication-resources/optipedia-free-optics-information/fg10_p24-25_zernike-polynomials}
  {\emph {\bibinfo {title} {Field Guide to Interferometric Optical Testing}}}\
  (\bibinfo  {publisher} {SPIE Press},\ \bibinfo {address} {Bellingham, WA},\
  \bibinfo {year} {2006})\BibitemShut {NoStop}%
\bibitem [{\citenamefont {Wang}\ \emph {et~al.}(2022)\citenamefont {Wang},
  \citenamefont {Li}, \citenamefont {Wang}, \citenamefont {Davey},
  \citenamefont {Li}, \citenamefont {Yang}, \citenamefont {Lin}, \citenamefont
  {Zheng}, \citenamefont {Bao},\ and\ \citenamefont
  {Elsheikh}}]{wang2022accuracy}%
  \BibitemOpen
  \bibfield  {author} {\bibinfo {author} {\bibfnamefont {J.}~\bibnamefont
  {Wang}}, \bibinfo {author} {\bibfnamefont {X.}~\bibnamefont {Li}}, \bibinfo
  {author} {\bibfnamefont {Z.}~\bibnamefont {Wang}}, \bibinfo {author}
  {\bibfnamefont {P.~G.}\ \bibnamefont {Davey}}, \bibinfo {author}
  {\bibfnamefont {Y.}~\bibnamefont {Li}}, \bibinfo {author} {\bibfnamefont
  {L.}~\bibnamefont {Yang}}, \bibinfo {author} {\bibfnamefont {M.}~\bibnamefont
  {Lin}}, \bibinfo {author} {\bibfnamefont {X.}~\bibnamefont {Zheng}}, \bibinfo
  {author} {\bibfnamefont {F.}~\bibnamefont {Bao}},\ and\ \bibinfo {author}
  {\bibfnamefont {A.}~\bibnamefont {Elsheikh}},\ }\bibfield  {title} {\bibinfo
  {title} {Accuracy and reliability of orthogonal polynomials in representing
  corneal topography},\ }\href@noop {} {\bibfield  {journal} {\bibinfo
  {journal} {Med. Nov. Technol. Devices}\ }\textbf {\bibinfo {volume} {15}},\
  \bibinfo {pages} {100133} (\bibinfo {year} {2022})}\BibitemShut {NoStop}%
\bibitem [{\citenamefont {Iskander}\ \emph {et~al.}(2002)\citenamefont
  {Iskander}, \citenamefont {Morelande}, \citenamefont {Collins},\ and\
  \citenamefont {Davis}}]{iskander2002modeling}%
  \BibitemOpen
  \bibfield  {author} {\bibinfo {author} {\bibfnamefont {D.~R.}\ \bibnamefont
  {Iskander}}, \bibinfo {author} {\bibfnamefont {M.~R.}\ \bibnamefont
  {Morelande}}, \bibinfo {author} {\bibfnamefont {M.~J.}\ \bibnamefont
  {Collins}},\ and\ \bibinfo {author} {\bibfnamefont {B.}~\bibnamefont
  {Davis}},\ }\bibfield  {title} {\bibinfo {title} {Modeling of corneal
  surfaces with radial polynomials},\ }\href@noop {} {\bibfield  {journal}
  {\bibinfo  {journal} {IEEE Trans. Biomed. Eng.}\ }\textbf {\bibinfo {volume}
  {49}},\ \bibinfo {pages} {320} (\bibinfo {year} {2002})}\BibitemShut
  {NoStop}%
\bibitem [{\citenamefont {Ye}\ \emph {et~al.}(2017)\citenamefont {Ye},
  \citenamefont {Chen}, \citenamefont {Li}, \citenamefont {Yuan},\ and\
  \citenamefont {Gao}}]{ye2017review}%
  \BibitemOpen
  \bibfield  {author} {\bibinfo {author} {\bibfnamefont {J.}~\bibnamefont
  {Ye}}, \bibinfo {author} {\bibfnamefont {L.}~\bibnamefont {Chen}}, \bibinfo
  {author} {\bibfnamefont {X.}~\bibnamefont {Li}}, \bibinfo {author}
  {\bibfnamefont {Q.}~\bibnamefont {Yuan}},\ and\ \bibinfo {author}
  {\bibfnamefont {Z.}~\bibnamefont {Gao}},\ }\bibfield  {title} {\bibinfo
  {title} {Review of optical freeform surface representation technique and its
  application},\ }\href@noop {} {\bibfield  {journal} {\bibinfo  {journal}
  {Opt. Eng.}\ }\textbf {\bibinfo {volume} {56}},\ \bibinfo {pages} {110901}
  (\bibinfo {year} {2017})}\BibitemShut {NoStop}%
\bibitem [{\citenamefont {Hewitt}\ and\ \citenamefont
  {Hewitt}(1979)}]{Hewitt1979}%
  \BibitemOpen
  \bibfield  {author} {\bibinfo {author} {\bibfnamefont {E.}~\bibnamefont
  {Hewitt}}\ and\ \bibinfo {author} {\bibfnamefont {R.~E.}\ \bibnamefont
  {Hewitt}},\ }\bibfield  {title} {\bibinfo {title} {The {Gibbs-Wilbraham}
  phenomenon: An episode in {Fourier} analysis},\ }\href
  {https://doi.org/10.1007/BF00330404} {\bibfield  {journal} {\bibinfo
  {journal} {Arch. Hist. Exact Sci.}\ }\textbf {\bibinfo {volume} {21}},\
  \bibinfo {pages} {129} (\bibinfo {year} {1979})}\BibitemShut {NoStop}%
\bibitem [{\citenamefont {Cakmakci}\ \emph {et~al.}(2008)\citenamefont
  {Cakmakci}, \citenamefont {Moore}, \citenamefont {Foroosh},\ and\
  \citenamefont {Rolland}}]{cakmakci2008optimal}%
  \BibitemOpen
  \bibfield  {author} {\bibinfo {author} {\bibfnamefont {O.}~\bibnamefont
  {Cakmakci}}, \bibinfo {author} {\bibfnamefont {B.}~\bibnamefont {Moore}},
  \bibinfo {author} {\bibfnamefont {H.}~\bibnamefont {Foroosh}},\ and\ \bibinfo
  {author} {\bibfnamefont {J.~P.}\ \bibnamefont {Rolland}},\ }\bibfield
  {title} {\bibinfo {title} {Optimal local shape description for rotationally
  non-symmetric optical surface design and analysis},\ }\href@noop {}
  {\bibfield  {journal} {\bibinfo  {journal} {Opt. Express}\ }\textbf {\bibinfo
  {volume} {16}},\ \bibinfo {pages} {1583} (\bibinfo {year}
  {2008})}\BibitemShut {NoStop}%
\bibitem [{\citenamefont {Kaya}\ and\ \citenamefont
  {Rolland}(2013)}]{kaya2013hybrid}%
  \BibitemOpen
  \bibfield  {author} {\bibinfo {author} {\bibfnamefont {I.}~\bibnamefont
  {Kaya}}\ and\ \bibinfo {author} {\bibfnamefont {J.~P.}\ \bibnamefont
  {Rolland}},\ }\bibfield  {title} {\bibinfo {title} {Hybrid {RBF} and local
  $\phi$-polynomial freeform surfaces},\ }\href@noop {} {\bibfield  {journal}
  {\bibinfo  {journal} {Adv. Opt. Technol.}\ }\textbf {\bibinfo {volume} {2}},\
  \bibinfo {pages} {81} (\bibinfo {year} {2013})}\BibitemShut {NoStop}%
\bibitem [{\citenamefont {Mahajan}(1995)}]{mahajan1995zernike}%
  \BibitemOpen
  \bibfield  {author} {\bibinfo {author} {\bibfnamefont {V.~N.}\ \bibnamefont
  {Mahajan}},\ }\bibfield  {title} {\bibinfo {title} {{Zernike-Gauss}
  polynomials and optical aberrations of systems with {Gaussian} pupils},\
  }\href@noop {} {\bibfield  {journal} {\bibinfo  {journal} {Appl. Opt.}\
  }\textbf {\bibinfo {volume} {34}},\ \bibinfo {pages} {8057} (\bibinfo {year}
  {1995})}\BibitemShut {NoStop}%
\bibitem [{\citenamefont {Czuchnowski}\ and\ \citenamefont
  {Prevedel}(2022)}]{czuchnowski2022zernike}%
  \BibitemOpen
  \bibfield  {author} {\bibinfo {author} {\bibfnamefont {J.}~\bibnamefont
  {Czuchnowski}}\ and\ \bibinfo {author} {\bibfnamefont {R.}~\bibnamefont
  {Prevedel}},\ }\bibfield  {title} {\bibinfo {title} {{Zernike} mode rescaling
  extends capabilities of adaptive optics for microscopy},\ }\href@noop {}
  {\bibfield  {journal} {\bibinfo  {journal} {Opt. Continuum}\ }\textbf
  {\bibinfo {volume} {1}},\ \bibinfo {pages} {2600} (\bibinfo {year}
  {2022})}\BibitemShut {NoStop}%
\bibitem [{\citenamefont {Aasi}\ \emph {et~al.}(2015)\citenamefont {Aasi} \emph
  {et~al.}}]{AdvancedLIGO}%
  \BibitemOpen
  \bibfield  {author} {\bibinfo {author} {\bibfnamefont {J.}~\bibnamefont
  {Aasi}} \emph {et~al.} (\bibinfo {collaboration} {LIGO Scientific
  Collaboration}),\ }\bibfield  {title} {\bibinfo {title} {Advanced {LIGO}},\
  }\href {http://stacks.iop.org/0264-9381/32/i=7/a=074001} {\bibfield
  {journal} {\bibinfo  {journal} {Class. Quantum Grav.}\ }\textbf {\bibinfo
  {volume} {32}},\ \bibinfo {pages} {074001} (\bibinfo {year}
  {2015})}\BibitemShut {NoStop}%
\bibitem [{\citenamefont {Acernese}\ \emph {et~al.}(2015)\citenamefont
  {Acernese}, \citenamefont {Agathos}, \citenamefont {Agatsuma}, \citenamefont
  {Aisa}, \citenamefont {Allemandou}, \citenamefont {Allocca}, \citenamefont
  {Amarni}, \citenamefont {Astone}, \citenamefont {Balestri}, \citenamefont
  {Ballardin} \emph {et~al.}}]{AdvancedVirgo}%
  \BibitemOpen
  \bibfield  {author} {\bibinfo {author} {\bibfnamefont {F.}~\bibnamefont
  {Acernese}}, \bibinfo {author} {\bibfnamefont {M.}~\bibnamefont {Agathos}},
  \bibinfo {author} {\bibfnamefont {K.}~\bibnamefont {Agatsuma}}, \bibinfo
  {author} {\bibfnamefont {D.}~\bibnamefont {Aisa}}, \bibinfo {author}
  {\bibfnamefont {N.}~\bibnamefont {Allemandou}}, \bibinfo {author}
  {\bibfnamefont {A.}~\bibnamefont {Allocca}}, \bibinfo {author} {\bibfnamefont
  {J.}~\bibnamefont {Amarni}}, \bibinfo {author} {\bibfnamefont
  {P.}~\bibnamefont {Astone}}, \bibinfo {author} {\bibfnamefont
  {G.}~\bibnamefont {Balestri}}, \bibinfo {author} {\bibfnamefont
  {G.}~\bibnamefont {Ballardin}}, \emph {et~al.},\ }\bibfield  {title}
  {\bibinfo {title} {{Advanced Virgo}: a second-generation interferometric
  gravitational wave detector},\ }\href
  {https://doi.org/10.1088/0264-9381/32/2/024001} {\bibfield  {journal}
  {\bibinfo  {journal} {Class. Quantum Grav.}\ }\textbf {\bibinfo {volume}
  {32}},\ \bibinfo {pages} {024001} (\bibinfo {year} {2015})}\BibitemShut
  {NoStop}%
\bibitem [{\citenamefont {Aso}\ \emph {et~al.}(2013)\citenamefont {Aso} \emph
  {et~al.}}]{KAGRA}%
  \BibitemOpen
  \bibfield  {author} {\bibinfo {author} {\bibfnamefont {Y.}~\bibnamefont
  {Aso}} \emph {et~al.},\ }\bibfield  {title} {\bibinfo {title} {Interferometer
  design of the {KAGRA} gravitational wave detector},\ }\href
  {https://doi.org/10.1103/PhysRevD.88.043007} {\bibfield  {journal} {\bibinfo
  {journal} {Phys. Rev. D}\ }\textbf {\bibinfo {volume} {88}},\ \bibinfo
  {pages} {043007} (\bibinfo {year} {2013})}\BibitemShut {NoStop}%
\bibitem [{\citenamefont {McCuller}\ \emph {et~al.}(2021)\citenamefont
  {McCuller}, \citenamefont {Dwyer}, \citenamefont {Green} \emph
  {et~al.}}]{McCuller2021}%
  \BibitemOpen
  \bibfield  {author} {\bibinfo {author} {\bibfnamefont {L.}~\bibnamefont
  {McCuller}}, \bibinfo {author} {\bibfnamefont {S.~E.}\ \bibnamefont {Dwyer}},
  \bibinfo {author} {\bibfnamefont {A.~C.}\ \bibnamefont {Green}}, \emph
  {et~al.},\ }\bibfield  {title} {\bibinfo {title} {{LIGO}'s quantum response
  to squeezed states},\ }\href {https://doi.org/10.1103/PhysRevD.104.062006}
  {\bibfield  {journal} {\bibinfo  {journal} {Phys. Rev. D}\ }\textbf {\bibinfo
  {volume} {104}},\ \bibinfo {pages} {062006} (\bibinfo {year}
  {2021})}\BibitemShut {NoStop}%
\bibitem [{\citenamefont {T\"oyr\"a}\ \emph {et~al.}(2017)\citenamefont
  {T\"oyr\"a}, \citenamefont {Brown}, \citenamefont {Davis}, \citenamefont
  {Song}, \citenamefont {Wormald}, \citenamefont {Harms}, \citenamefont
  {Miao},\ and\ \citenamefont {Freise}}]{Toyra17}%
  \BibitemOpen
  \bibfield  {author} {\bibinfo {author} {\bibfnamefont {D.}~\bibnamefont
  {T\"oyr\"a}}, \bibinfo {author} {\bibfnamefont {D.}~\bibnamefont {Brown}},
  \bibinfo {author} {\bibfnamefont {M.}~\bibnamefont {Davis}}, \bibinfo
  {author} {\bibfnamefont {S.}~\bibnamefont {Song}}, \bibinfo {author}
  {\bibfnamefont {A.}~\bibnamefont {Wormald}}, \bibinfo {author} {\bibfnamefont
  {J.}~\bibnamefont {Harms}}, \bibinfo {author} {\bibfnamefont
  {H.}~\bibnamefont {Miao}},\ and\ \bibinfo {author} {\bibfnamefont
  {A.}~\bibnamefont {Freise}},\ }\bibfield  {title} {\bibinfo {title}
  {Multi-spatial-mode effects in squeezed-light-enhanced interferometric
  gravitational wave detectors},\ }\href
  {https://doi.org/10.1103/PhysRevD.96.022006} {\bibfield  {journal} {\bibinfo
  {journal} {Phys. Rev. D}\ }\textbf {\bibinfo {volume} {96}},\ \bibinfo
  {pages} {022006} (\bibinfo {year} {2017})}\BibitemShut {NoStop}%
\bibitem [{\citenamefont {Grebien}\ \emph {et~al.}(2026)\citenamefont
  {Grebien}, \citenamefont {Gurs}, \citenamefont {Schnabel},\ and\
  \citenamefont {Korobko}}]{Korobko26}%
  \BibitemOpen
  \bibfield  {author} {\bibinfo {author} {\bibfnamefont {S.}~\bibnamefont
  {Grebien}}, \bibinfo {author} {\bibfnamefont {J.}~\bibnamefont {Gurs}},
  \bibinfo {author} {\bibfnamefont {R.}~\bibnamefont {Schnabel}},\ and\
  \bibinfo {author} {\bibfnamefont {M.}~\bibnamefont {Korobko}},\ }\bibfield
  {title} {\bibinfo {title} {Hyperloss from coherent spatial-mode mixing in
  quantum-correlated networks},\ }\href
  {https://doi.org/10.1038/s41467-026-75899-5} {\bibfield  {journal} {\bibinfo
  {journal} {Nat. Commun.}\ }\textbf {\bibinfo {volume} {17}},\ \bibinfo
  {pages} {7270} (\bibinfo {year} {2026})}\BibitemShut {NoStop}%
\bibitem [{\citenamefont {Kuns}\ and\ \citenamefont
  {Brown}(2026)}]{KunnsBrown26}%
  \BibitemOpen
  \bibfield  {author} {\bibinfo {author} {\bibfnamefont {K.}~\bibnamefont
  {Kuns}}\ and\ \bibinfo {author} {\bibfnamefont {D.}~\bibnamefont {Brown}},\
  }\bibfield  {title} {\bibinfo {title} {Squeezed state degradations due to
  mode mismatch and thermal aberrations in gravitational wave detectors},\
  }\href {https://doi.org/10.1103/97jj-h679} {\bibfield  {journal} {\bibinfo
  {journal} {Phys. Rev. D}\ }\textbf {\bibinfo {volume} {114}},\ \bibinfo
  {pages} {042003} (\bibinfo {year} {2026})}\BibitemShut {NoStop}%
\bibitem [{\citenamefont {Maggiore}\ \emph {et~al.}(2025)\citenamefont
  {Maggiore}, \citenamefont {Freise}, \citenamefont {Perry}, \citenamefont
  {Mow-Lowry}, \citenamefont {Ruggi}, \citenamefont {Mantovani}, \citenamefont
  {Casanueva~Diaz}, \citenamefont {Brown}, \citenamefont {Tapia
  San~Mart{\'\i}n}, \citenamefont {Tacca},\ and\ \citenamefont
  {Bersanetti}}]{Maggiore25}%
  \BibitemOpen
  \bibfield  {author} {\bibinfo {author} {\bibfnamefont {R.}~\bibnamefont
  {Maggiore}}, \bibinfo {author} {\bibfnamefont {A.}~\bibnamefont {Freise}},
  \bibinfo {author} {\bibfnamefont {J.~W.}\ \bibnamefont {Perry}}, \bibinfo
  {author} {\bibfnamefont {C.~M.}\ \bibnamefont {Mow-Lowry}}, \bibinfo {author}
  {\bibfnamefont {P.}~\bibnamefont {Ruggi}}, \bibinfo {author} {\bibfnamefont
  {M.}~\bibnamefont {Mantovani}}, \bibinfo {author} {\bibfnamefont
  {J.}~\bibnamefont {Casanueva~Diaz}}, \bibinfo {author} {\bibfnamefont
  {D.}~\bibnamefont {Brown}}, \bibinfo {author} {\bibfnamefont {E.~N.}\
  \bibnamefont {Tapia San~Mart{\'\i}n}}, \bibinfo {author} {\bibfnamefont
  {M.}~\bibnamefont {Tacca}},\ and\ \bibinfo {author} {\bibfnamefont
  {D.}~\bibnamefont {Bersanetti}},\ }\bibfield  {title} {\bibinfo {title}
  {Angular control noise in {Advanced Virgo} and implications for the {Einstein
  Telescope}},\ }\href {https://doi.org/10.1103/PhysRevD.111.102003} {\bibfield
   {journal} {\bibinfo  {journal} {Phys. Rev. D}\ }\textbf {\bibinfo {volume}
  {111}},\ \bibinfo {pages} {102003} (\bibinfo {year} {2025})}\BibitemShut
  {NoStop}%
\bibitem [{\citenamefont {Tapia San~Mart{\'\i}n}\ \emph
  {et~al.}(2023)\citenamefont {Tapia San~Mart{\'\i}n}, \citenamefont
  {Valentini}, \citenamefont {Bersanetti}, \citenamefont {Was}, \citenamefont
  {Maggiore}, \citenamefont {van Dael}, \citenamefont {Perry}, \citenamefont
  {Swinkels}, \citenamefont {Mantovani}, \citenamefont {Freise},\ and\
  \citenamefont {Tacca}}]{Taipa23}%
  \BibitemOpen
  \bibfield  {author} {\bibinfo {author} {\bibfnamefont {E.~N.}\ \bibnamefont
  {Tapia San~Mart{\'\i}n}}, \bibinfo {author} {\bibfnamefont {M.}~\bibnamefont
  {Valentini}}, \bibinfo {author} {\bibfnamefont {D.}~\bibnamefont
  {Bersanetti}}, \bibinfo {author} {\bibfnamefont {M.}~\bibnamefont {Was}},
  \bibinfo {author} {\bibfnamefont {R.}~\bibnamefont {Maggiore}}, \bibinfo
  {author} {\bibfnamefont {M.}~\bibnamefont {van Dael}}, \bibinfo {author}
  {\bibfnamefont {J.~W.}\ \bibnamefont {Perry}}, \bibinfo {author}
  {\bibfnamefont {B.~L.}\ \bibnamefont {Swinkels}}, \bibinfo {author}
  {\bibfnamefont {M.}~\bibnamefont {Mantovani}}, \bibinfo {author}
  {\bibfnamefont {A.}~\bibnamefont {Freise}},\ and\ \bibinfo {author}
  {\bibfnamefont {M.}~\bibnamefont {Tacca}},\ }\bibfield  {title} {\bibinfo
  {title} {A {MIMO} approach for longitudinal sensing and control noise
  projections of {Advanced Virgo} gravitational wave detector},\ }\href
  {https://doi.org/10.1088/1361-6382/aceb4e} {\bibfield  {journal} {\bibinfo
  {journal} {Class. Quantum Grav.}\ }\textbf {\bibinfo {volume} {40}},\
  \bibinfo {pages} {185008} (\bibinfo {year} {2023})}\BibitemShut {NoStop}%
\bibitem [{\citenamefont {Evans}\ \emph {et~al.}(2015)\citenamefont {Evans},
  \citenamefont {Gras}, \citenamefont {Fritschel} \emph {et~al.}}]{Evans15}%
  \BibitemOpen
  \bibfield  {author} {\bibinfo {author} {\bibfnamefont {M.}~\bibnamefont
  {Evans}}, \bibinfo {author} {\bibfnamefont {S.}~\bibnamefont {Gras}},
  \bibinfo {author} {\bibfnamefont {P.}~\bibnamefont {Fritschel}}, \emph
  {et~al.},\ }\bibfield  {title} {\bibinfo {title} {Observation of parametric
  instability in {Advanced LIGO}},\ }\href
  {https://doi.org/10.1103/PhysRevLett.114.161102} {\bibfield  {journal}
  {\bibinfo  {journal} {Phys. Rev. Lett.}\ }\textbf {\bibinfo {volume} {114}},\
  \bibinfo {pages} {161102} (\bibinfo {year} {2015})}\BibitemShut {NoStop}%
\bibitem [{\citenamefont {Pinard}\ \emph {et~al.}(2016)\citenamefont {Pinard},
  \citenamefont {Michel}, \citenamefont {Sassolas}, \citenamefont {Balzarini},
  \citenamefont {Degallaix}, \citenamefont {Dolique}, \citenamefont {Flaminio},
  \citenamefont {Forest}, \citenamefont {Granata}, \citenamefont {Lagrange}
  \emph {et~al.}}]{pinard2016mirrors}%
  \BibitemOpen
  \bibfield  {author} {\bibinfo {author} {\bibfnamefont {L.}~\bibnamefont
  {Pinard}}, \bibinfo {author} {\bibfnamefont {C.}~\bibnamefont {Michel}},
  \bibinfo {author} {\bibfnamefont {B.}~\bibnamefont {Sassolas}}, \bibinfo
  {author} {\bibfnamefont {L.}~\bibnamefont {Balzarini}}, \bibinfo {author}
  {\bibfnamefont {J.}~\bibnamefont {Degallaix}}, \bibinfo {author}
  {\bibfnamefont {V.}~\bibnamefont {Dolique}}, \bibinfo {author} {\bibfnamefont
  {R.}~\bibnamefont {Flaminio}}, \bibinfo {author} {\bibfnamefont
  {D.}~\bibnamefont {Forest}}, \bibinfo {author} {\bibfnamefont
  {M.}~\bibnamefont {Granata}}, \bibinfo {author} {\bibfnamefont
  {B.}~\bibnamefont {Lagrange}}, \emph {et~al.},\ }\bibfield  {title} {\bibinfo
  {title} {Mirrors used in the {LIGO} interferometers for first detection of
  gravitational waves},\ }\href@noop {} {\bibfield  {journal} {\bibinfo
  {journal} {Appl. Opt.}\ }\textbf {\bibinfo {volume} {56}},\ \bibinfo {pages}
  {C11} (\bibinfo {year} {2016})}\BibitemShut {NoStop}%
\bibitem [{\citenamefont {Degallaix}\ \emph {et~al.}(2019)\citenamefont
  {Degallaix}, \citenamefont {Michel}, \citenamefont {Sassolas}, \citenamefont
  {Allocca}, \citenamefont {Cagnoli}, \citenamefont {Balzarini}, \citenamefont
  {Dolique}, \citenamefont {Flaminio}, \citenamefont {Forest}, \citenamefont
  {Granata} \emph {et~al.}}]{Degallaix2019}%
  \BibitemOpen
  \bibfield  {author} {\bibinfo {author} {\bibfnamefont {J.}~\bibnamefont
  {Degallaix}}, \bibinfo {author} {\bibfnamefont {C.}~\bibnamefont {Michel}},
  \bibinfo {author} {\bibfnamefont {B.}~\bibnamefont {Sassolas}}, \bibinfo
  {author} {\bibfnamefont {A.}~\bibnamefont {Allocca}}, \bibinfo {author}
  {\bibfnamefont {G.}~\bibnamefont {Cagnoli}}, \bibinfo {author} {\bibfnamefont
  {L.}~\bibnamefont {Balzarini}}, \bibinfo {author} {\bibfnamefont
  {V.}~\bibnamefont {Dolique}}, \bibinfo {author} {\bibfnamefont
  {R.}~\bibnamefont {Flaminio}}, \bibinfo {author} {\bibfnamefont
  {D.}~\bibnamefont {Forest}}, \bibinfo {author} {\bibfnamefont
  {M.}~\bibnamefont {Granata}}, \emph {et~al.},\ }\bibfield  {title} {\bibinfo
  {title} {Large and extremely low loss: the unique challenges of gravitational
  wave mirrors},\ }\href@noop {} {\bibfield  {journal} {\bibinfo  {journal} {J.
  Opt. Soc. Am. A}\ }\textbf {\bibinfo {volume} {36}},\ \bibinfo {pages} {C85}
  (\bibinfo {year} {2019})}\BibitemShut {NoStop}%
\bibitem [{\citenamefont {Vajente}(2014)}]{vajente2014situ}%
  \BibitemOpen
  \bibfield  {author} {\bibinfo {author} {\bibfnamefont {G.}~\bibnamefont
  {Vajente}},\ }\bibfield  {title} {\bibinfo {title} {In situ correction of
  mirror surface to reduce round-trip losses in {Fabry--Perot} cavities},\
  }\href@noop {} {\bibfield  {journal} {\bibinfo  {journal} {Appl. Opt.}\
  }\textbf {\bibinfo {volume} {53}},\ \bibinfo {pages} {1459} (\bibinfo {year}
  {2014})}\BibitemShut {NoStop}%
\bibitem [{\citenamefont {Hello}\ and\ \citenamefont
  {Vinet}(1990)}]{hello1990analytical}%
  \BibitemOpen
  \bibfield  {author} {\bibinfo {author} {\bibfnamefont {P.}~\bibnamefont
  {Hello}}\ and\ \bibinfo {author} {\bibfnamefont {J.-Y.}\ \bibnamefont
  {Vinet}},\ }\bibfield  {title} {\bibinfo {title} {Analytical models of
  thermal aberrations in massive mirrors heated by high power laser beams},\
  }\href@noop {} {\bibfield  {journal} {\bibinfo  {journal} {J. Phys.
  (France)}\ }\textbf {\bibinfo {volume} {51}},\ \bibinfo {pages} {1267}
  (\bibinfo {year} {1990})}\BibitemShut {NoStop}%
\bibitem [{\citenamefont {King}\ \emph {et~al.}(2015)\citenamefont {King},
  \citenamefont {Levin}, \citenamefont {Ottaway},\ and\ \citenamefont
  {Veitch}}]{king2015modeling}%
  \BibitemOpen
  \bibfield  {author} {\bibinfo {author} {\bibfnamefont {E.}~\bibnamefont
  {King}}, \bibinfo {author} {\bibfnamefont {Y.}~\bibnamefont {Levin}},
  \bibinfo {author} {\bibfnamefont {D.}~\bibnamefont {Ottaway}},\ and\ \bibinfo
  {author} {\bibfnamefont {P.}~\bibnamefont {Veitch}},\ }\bibfield  {title}
  {\bibinfo {title} {Modeling thermoelastic distortion of optics using
  elastodynamic reciprocity},\ }\href@noop {} {\bibfield  {journal} {\bibinfo
  {journal} {Phys. Rev. D}\ }\textbf {\bibinfo {volume} {92}},\ \bibinfo
  {pages} {022005} (\bibinfo {year} {2015})}\BibitemShut {NoStop}%
\bibitem [{\citenamefont {Jia}\ \emph {et~al.}(2021)\citenamefont {Jia},
  \citenamefont {Yamamoto}, \citenamefont {Kuns}, \citenamefont {Effler},
  \citenamefont {Evans}, \citenamefont {Fritschel}, \citenamefont {Abbott},
  \citenamefont {Adams}, \citenamefont {Adhikari}, \citenamefont {Ananyeva}
  \emph {et~al.}}]{jia2021point}%
  \BibitemOpen
  \bibfield  {author} {\bibinfo {author} {\bibfnamefont {W.}~\bibnamefont
  {Jia}}, \bibinfo {author} {\bibfnamefont {H.}~\bibnamefont {Yamamoto}},
  \bibinfo {author} {\bibfnamefont {K.}~\bibnamefont {Kuns}}, \bibinfo {author}
  {\bibfnamefont {A.}~\bibnamefont {Effler}}, \bibinfo {author} {\bibfnamefont
  {M.}~\bibnamefont {Evans}}, \bibinfo {author} {\bibfnamefont
  {P.}~\bibnamefont {Fritschel}}, \bibinfo {author} {\bibfnamefont
  {R.}~\bibnamefont {Abbott}}, \bibinfo {author} {\bibfnamefont
  {C.}~\bibnamefont {Adams}}, \bibinfo {author} {\bibfnamefont {R.~X.}\
  \bibnamefont {Adhikari}}, \bibinfo {author} {\bibfnamefont {A.}~\bibnamefont
  {Ananyeva}}, \emph {et~al.},\ }\bibfield  {title} {\bibinfo {title} {Point
  absorber limits to future gravitational-wave detectors},\ }\href@noop {}
  {\bibfield  {journal} {\bibinfo  {journal} {Phys. Rev. Lett.}\ }\textbf
  {\bibinfo {volume} {127}},\ \bibinfo {pages} {241102} (\bibinfo {year}
  {2021})}\BibitemShut {NoStop}%
\bibitem [{\citenamefont {Rosauer}\ \emph {et~al.}(2025)\citenamefont
  {Rosauer}, \citenamefont {Cao}, \citenamefont {Bhattacharya}, \citenamefont
  {Carney}, \citenamefont {Johnson}, \citenamefont {Levin}, \citenamefont
  {Liang}, \citenamefont {Ma}, \citenamefont {Martin~Gutierrez}, \citenamefont
  {Padilla} \emph {et~al.}}]{rosauer2025demonstration}%
  \BibitemOpen
  \bibfield  {author} {\bibinfo {author} {\bibfnamefont {T.}~\bibnamefont
  {Rosauer}}, \bibinfo {author} {\bibfnamefont {H.~T.}\ \bibnamefont {Cao}},
  \bibinfo {author} {\bibfnamefont {M.}~\bibnamefont {Bhattacharya}}, \bibinfo
  {author} {\bibfnamefont {P.}~\bibnamefont {Carney}}, \bibinfo {author}
  {\bibfnamefont {L.}~\bibnamefont {Johnson}}, \bibinfo {author} {\bibfnamefont
  {S.}~\bibnamefont {Levin}}, \bibinfo {author} {\bibfnamefont
  {C.}~\bibnamefont {Liang}}, \bibinfo {author} {\bibfnamefont
  {X.}~\bibnamefont {Ma}}, \bibinfo {author} {\bibfnamefont {L.}~\bibnamefont
  {Martin~Gutierrez}}, \bibinfo {author} {\bibfnamefont {M.}~\bibnamefont
  {Padilla}}, \emph {et~al.},\ }\bibfield  {title} {\bibinfo {title}
  {Demonstration of a next-generation wavefront actuator for gravitational-wave
  detection},\ }\href {https://doi.org/10.1364/OPTICA.567608} {\bibfield
  {journal} {\bibinfo  {journal} {Optica}\ }\textbf {\bibinfo {volume} {12}},\
  \bibinfo {pages} {1569} (\bibinfo {year} {2025})}\BibitemShut {NoStop}%
\bibitem [{\citenamefont {Richardson}\ \emph {et~al.}(2022)\citenamefont
  {Richardson}, \citenamefont {Pandey}, \citenamefont {Bytyqi}, \citenamefont
  {Edo},\ and\ \citenamefont {Adhikari}}]{richardson2022optimizing}%
  \BibitemOpen
  \bibfield  {author} {\bibinfo {author} {\bibfnamefont {J.~W.}\ \bibnamefont
  {Richardson}}, \bibinfo {author} {\bibfnamefont {S.}~\bibnamefont {Pandey}},
  \bibinfo {author} {\bibfnamefont {E.}~\bibnamefont {Bytyqi}}, \bibinfo
  {author} {\bibfnamefont {T.}~\bibnamefont {Edo}},\ and\ \bibinfo {author}
  {\bibfnamefont {R.~X.}\ \bibnamefont {Adhikari}},\ }\bibfield  {title}
  {\bibinfo {title} {Optimizing gravitational-wave detector design for squeezed
  light},\ }\href@noop {} {\bibfield  {journal} {\bibinfo  {journal} {Phys.
  Rev. D}\ }\textbf {\bibinfo {volume} {105}},\ \bibinfo {pages} {102002}
  (\bibinfo {year} {2022})}\BibitemShut {NoStop}%
\bibitem [{\citenamefont {Tao}\ \emph {et~al.}(2026)\citenamefont {Tao},
  \citenamefont {Capocasa},\ and\ \citenamefont
  {Barsuglia}}]{tao2026optimizing}%
  \BibitemOpen
  \bibfield  {author} {\bibinfo {author} {\bibfnamefont {L.}~\bibnamefont
  {Tao}}, \bibinfo {author} {\bibfnamefont {E.}~\bibnamefont {Capocasa}},\ and\
  \bibinfo {author} {\bibfnamefont {M.}~\bibnamefont {Barsuglia}},\ }\href
  {https://arxiv.org/abs/2610.07965} {\bibinfo {title} {Optimizing
  {Laguerre-Gaussian} mode interferometry in gravitational-wave detectors
  through modal degeneracy breaking}} (\bibinfo {year} {2026}),\ \Eprint
  {https://arxiv.org/abs/2610.07965} {arXiv:2610.07965 [astro-ph.IM]}
  \BibitemShut {NoStop}%
\bibitem [{\citenamefont {Brown}\ \emph {et~al.}(2016)\citenamefont {Brown},
  \citenamefont {Smith},\ and\ \citenamefont {Freise}}]{brown2016fast}%
  \BibitemOpen
  \bibfield  {author} {\bibinfo {author} {\bibfnamefont {D.}~\bibnamefont
  {Brown}}, \bibinfo {author} {\bibfnamefont {R.}~\bibnamefont {Smith}},\ and\
  \bibinfo {author} {\bibfnamefont {A.}~\bibnamefont {Freise}},\ }\bibfield
  {title} {\bibinfo {title} {Fast simulation of {Gaussian}-mode scattering for
  precision interferometry},\ }\href@noop {} {\bibfield  {journal} {\bibinfo
  {journal} {J. Opt.}\ }\textbf {\bibinfo {volume} {18}},\ \bibinfo {pages}
  {025604} (\bibinfo {year} {2016})}\BibitemShut {NoStop}%
\bibitem [{\citenamefont {{ET Science Team}}(2010)}]{ETCDR}%
  \BibitemOpen
  \bibfield  {author} {\bibinfo {author} {\bibnamefont {{ET Science Team}}},\
  }\href@noop {} {\emph {\bibinfo {title} {{Einstein} gravitational wave
  {Telescope} conceptual design study}}},\ \bibinfo {type} {Tech. Rep.}\
  \bibinfo {number} {ET-0106C-10}\ (\bibinfo  {institution} {ET},\ \bibinfo
  {year} {2010})\BibitemShut {NoStop}%
\bibitem [{\citenamefont {{The ET Collaboration}}(2020)}]{ET2020DRU}%
  \BibitemOpen
  \bibfield  {author} {\bibinfo {author} {\bibnamefont {{The ET
  Collaboration}}},\ }\href@noop {} {\emph {\bibinfo {title} {{Design Report
  Update 2020 for the {Einstein} Telescope}}}},\ \bibinfo {type} {Tech. Rep.}\
  \bibinfo {number} {ET-0007C-20}\ (\bibinfo  {institution} {Einstein Telescope
  Collaboration},\ \bibinfo {year} {2020})\BibitemShut {NoStop}%
\bibitem [{\citenamefont {{ETO Design Task Force}}\ \emph
  {et~al.}(2025)\citenamefont {{ETO Design Task Force}}, \citenamefont
  {Sorrentino} \emph {et~al.}}]{ET2025DL}%
  \BibitemOpen
  \bibfield  {author} {\bibinfo {author} {\bibnamefont {{ETO Design Task
  Force}}}, \bibinfo {author} {\bibfnamefont {F.}~\bibnamefont {Sorrentino}},
  \emph {et~al.},\ }\href {https://edms.cern.ch/document/3373921} {\emph
  {\bibinfo {title} {The {ET} Baseline Detector Layout}}},\ \bibinfo {type}
  {Technical Report}\ \bibinfo {number} {EDMS 3373921; ET-0482A-25}\ (\bibinfo
  {institution} {Einstein Telescope Organisation},\ \bibinfo {year}
  {2025})\BibitemShut {NoStop}%
\bibitem [{\citenamefont {Abac}\ \emph {et~al.}(2025)\citenamefont {Abac},
  \citenamefont {Abramo}, \citenamefont {Albanesi} \emph
  {et~al.}}]{ETbluebook}%
  \BibitemOpen
  \bibfield  {author} {\bibinfo {author} {\bibfnamefont {A.}~\bibnamefont
  {Abac}}, \bibinfo {author} {\bibfnamefont {R.}~\bibnamefont {Abramo}},
  \bibinfo {author} {\bibfnamefont {S.}~\bibnamefont {Albanesi}}, \emph
  {et~al.},\ }\href {https://arxiv.org/abs/2503.12263} {\bibinfo {title} {The
  science of the {Einstein Telescope}}} (\bibinfo {year} {2025}),\ \Eprint
  {https://arxiv.org/abs/2503.12263} {arXiv:2503.12263 [gr-qc]} \BibitemShut
  {NoStop}%
\bibitem [{\citenamefont {Branchesi}\ \emph {et~al.}(2023)\citenamefont
  {Branchesi}, \citenamefont {Maggiore}, \citenamefont {Alonso} \emph
  {et~al.}}]{ETCoBA}%
  \BibitemOpen
  \bibfield  {author} {\bibinfo {author} {\bibfnamefont {M.}~\bibnamefont
  {Branchesi}}, \bibinfo {author} {\bibfnamefont {M.}~\bibnamefont {Maggiore}},
  \bibinfo {author} {\bibfnamefont {D.}~\bibnamefont {Alonso}}, \emph
  {et~al.},\ }\bibfield  {title} {\bibinfo {title} {Science with the {Einstein
  Telescope}: a comparison of different designs},\ }\href
  {https://doi.org/10.1088/1475-7516/2023/07/068} {\bibfield  {journal}
  {\bibinfo  {journal} {J. Cosmol. Astropart. Phys.}\ }\textbf {\bibinfo
  {volume} {2023}}\bibinfo  {number} { (07)},\ \bibinfo {pages}
  {068}}\BibitemShut {NoStop}%
\bibitem [{\citenamefont {Utina}\ \emph {et~al.}(2022)\citenamefont {Utina},
  \citenamefont {Amato}, \citenamefont {Arends}, \citenamefont {Arina},
  \citenamefont {de~Baar}, \citenamefont {Baars}, \citenamefont {Baer},
  \citenamefont {van Bakel}, \citenamefont {Beaumont}, \citenamefont
  {Bertolini} \emph {et~al.}}]{Utina}%
  \BibitemOpen
\bibfield  {number} {  }\bibfield  {author} {\bibinfo {author} {\bibfnamefont
  {A.}~\bibnamefont {Utina}}, \bibinfo {author} {\bibfnamefont
  {A.}~\bibnamefont {Amato}}, \bibinfo {author} {\bibfnamefont
  {J.}~\bibnamefont {Arends}}, \bibinfo {author} {\bibfnamefont
  {C.}~\bibnamefont {Arina}}, \bibinfo {author} {\bibfnamefont
  {M.}~\bibnamefont {de~Baar}}, \bibinfo {author} {\bibfnamefont
  {M.}~\bibnamefont {Baars}}, \bibinfo {author} {\bibfnamefont
  {P.}~\bibnamefont {Baer}}, \bibinfo {author} {\bibfnamefont {N.}~\bibnamefont
  {van Bakel}}, \bibinfo {author} {\bibfnamefont {W.}~\bibnamefont {Beaumont}},
  \bibinfo {author} {\bibfnamefont {A.}~\bibnamefont {Bertolini}}, \emph
  {et~al.},\ }\bibfield  {title} {\bibinfo {title} {{ETpathfinder}: a cryogenic
  testbed for interferometric gravitational-wave detectors},\ }\href@noop {}
  {\bibfield  {journal} {\bibinfo  {journal} {Class. Quantum Grav.}\ }\textbf
  {\bibinfo {volume} {39}},\ \bibinfo {pages} {215008} (\bibinfo {year}
  {2022})}\BibitemShut {NoStop}%
\bibitem [{\citenamefont {Degallaix}(2020)}]{DEGALLAIX2020100587}%
  \BibitemOpen
  \bibfield  {author} {\bibinfo {author} {\bibfnamefont {J.}~\bibnamefont
  {Degallaix}},\ }\bibfield  {title} {\bibinfo {title} {{OSCAR}: A {MATLAB}
  based package to simulate realistic optical cavities},\ }\href
  {https://doi.org/https://doi.org/10.1016/j.softx.2020.100587} {\bibfield
  {journal} {\bibinfo  {journal} {SoftwareX}\ }\textbf {\bibinfo {volume}
  {12}},\ \bibinfo {pages} {100587} (\bibinfo {year} {2020})}\BibitemShut
  {NoStop}%
\bibitem [{\citenamefont {Sieber}\ \emph {et~al.}(2018)\citenamefont {Sieber},
  \citenamefont {Yi},\ and\ \citenamefont {Gengenbach}}]{app8122338}%
  \BibitemOpen
  \bibfield  {author} {\bibinfo {author} {\bibfnamefont {I.}~\bibnamefont
  {Sieber}}, \bibinfo {author} {\bibfnamefont {A.~Y.}\ \bibnamefont {Yi}},\
  and\ \bibinfo {author} {\bibfnamefont {U.}~\bibnamefont {Gengenbach}},\
  }\bibfield  {title} {\bibinfo {title} {Metrology data-based simulation of
  freeform optics},\ }\href {https://doi.org/10.3390/app8122338} {\bibfield
  {journal} {\bibinfo  {journal} {Appl. Sci.}\ }\textbf {\bibinfo {volume}
  {8}},\ \bibinfo {pages} {2338} (\bibinfo {year} {2018})}\BibitemShut
  {NoStop}%
\bibitem [{\citenamefont {Sieber}\ \emph {et~al.}(2016)\citenamefont {Sieber},
  \citenamefont {Li}, \citenamefont {Gengenbach}, \citenamefont {Beckert},
  \citenamefont {Steinkopf},\ and\ \citenamefont {Yi}}]{Sieber:16}%
  \BibitemOpen
  \bibfield  {author} {\bibinfo {author} {\bibfnamefont {I.}~\bibnamefont
  {Sieber}}, \bibinfo {author} {\bibfnamefont {L.}~\bibnamefont {Li}}, \bibinfo
  {author} {\bibfnamefont {U.}~\bibnamefont {Gengenbach}}, \bibinfo {author}
  {\bibfnamefont {E.}~\bibnamefont {Beckert}}, \bibinfo {author} {\bibfnamefont
  {R.}~\bibnamefont {Steinkopf}},\ and\ \bibinfo {author} {\bibfnamefont
  {A.~Y.}\ \bibnamefont {Yi}},\ }\bibfield  {title} {\bibinfo {title} {Optical
  performance simulation of free-form optics for an eye implant based on a
  measurement data enhanced model},\ }\href
  {https://doi.org/10.1364/AO.55.006671} {\bibfield  {journal} {\bibinfo
  {journal} {Appl. Opt.}\ }\textbf {\bibinfo {volume} {55}},\ \bibinfo {pages}
  {6671} (\bibinfo {year} {2016})}\BibitemShut {NoStop}%
\bibitem [{\citenamefont {Bianchi}\ \emph {et~al.}(2026)\citenamefont
  {Bianchi}, \citenamefont {Green}, \citenamefont {Degallaix}, \citenamefont
  {Feldmann}, \citenamefont {Soflau},\ and\ \citenamefont
  {Freise}}]{Bianchi2026}%
  \BibitemOpen
  \bibfield  {author} {\bibinfo {author} {\bibfnamefont {A.}~\bibnamefont
  {Bianchi}}, \bibinfo {author} {\bibfnamefont {A.~C.}\ \bibnamefont {Green}},
  \bibinfo {author} {\bibfnamefont {J.}~\bibnamefont {Degallaix}}, \bibinfo
  {author} {\bibfnamefont {F.~A.}\ \bibnamefont {Feldmann}}, \bibinfo {author}
  {\bibfnamefont {A.}~\bibnamefont {Soflau}},\ and\ \bibinfo {author}
  {\bibfnamefont {A.}~\bibnamefont {Freise}},\ }\bibfield  {title} {\bibinfo
  {title} {Mirror surface evaluation for the {Einstein Telescope} using virtual
  mirror maps},\ }\href {https://doi.org/10.1103/t2r5-wv5x} {\bibfield
  {journal} {\bibinfo  {journal} {Phys. Rev. D}\ }\textbf {\bibinfo {volume}
  {114}},\ \bibinfo {pages} {123015} (\bibinfo {year} {2026})}\BibitemShut
  {NoStop}%
\bibitem [{\citenamefont {Bond}(2014)}]{phd.bond2014}%
  \BibitemOpen
  \bibfield  {author} {\bibinfo {author} {\bibfnamefont {C.}~\bibnamefont
  {Bond}},\ }\emph {\bibinfo {title} {How to stay in shape: Overcoming beam and
  mirror distortions in advanced gravitational wave interferometers}},\ \href
  {http://etheses.bham.ac.uk/5223/2/Bond14PhD.pdf} {Ph.D. thesis},\ \bibinfo
  {school} {University of Birmingham} (\bibinfo {year} {2014})\BibitemShut
  {NoStop}%
\bibitem [{\citenamefont {Brown}\ \emph {et~al.}(2026)\citenamefont {Brown},
  \citenamefont {Freise}, \citenamefont {Gobeil}, \citenamefont {Green},
  \citenamefont {Jones}, \citenamefont {van~der Kolk}, \citenamefont {Kuns},
  \citenamefont {Leavey}, \citenamefont {Rowlinson},\ and\ \citenamefont
  {Sallé}}]{finesse3-zenodo}%
  \BibitemOpen
  \bibfield  {author} {\bibinfo {author} {\bibfnamefont {D.~D.}\ \bibnamefont
  {Brown}}, \bibinfo {author} {\bibfnamefont {A.}~\bibnamefont {Freise}},
  \bibinfo {author} {\bibfnamefont {J.}~\bibnamefont {Gobeil}}, \bibinfo
  {author} {\bibfnamefont {A.}~\bibnamefont {Green}}, \bibinfo {author}
  {\bibfnamefont {P.}~\bibnamefont {Jones}}, \bibinfo {author} {\bibfnamefont
  {M.}~\bibnamefont {van~der Kolk}}, \bibinfo {author} {\bibfnamefont
  {K.}~\bibnamefont {Kuns}}, \bibinfo {author} {\bibfnamefont {S.}~\bibnamefont
  {Leavey}}, \bibinfo {author} {\bibfnamefont {S.}~\bibnamefont {Rowlinson}},\
  and\ \bibinfo {author} {\bibfnamefont {M.}~\bibnamefont {Sallé}},\ }\href
  {https://doi.org/10.5281/zenodo.821363} {\bibinfo {title} {Finesse}}
  (\bibinfo {year} {2026}),\ \bibinfo {note}
  {\url{https://doi.org/10.5281/zenodo.821363}}\BibitemShut {NoStop}%
\bibitem [{\citenamefont {Tao}\ \emph {et~al.}(2020)\citenamefont {Tao},
  \citenamefont {Green},\ and\ \citenamefont {Fulda}}]{Tao2020}%
  \BibitemOpen
  \bibfield  {author} {\bibinfo {author} {\bibfnamefont {L.}~\bibnamefont
  {Tao}}, \bibinfo {author} {\bibfnamefont {A.}~\bibnamefont {Green}},\ and\
  \bibinfo {author} {\bibfnamefont {P.}~\bibnamefont {Fulda}},\ }\bibfield
  {title} {\bibinfo {title} {Higher-order {Hermite-Gauss} modes as a robust
  flat beam in interferometric gravitational wave detectors},\ }\href
  {https://doi.org/10.1103/PhysRevD.102.122002} {\bibfield  {journal} {\bibinfo
   {journal} {Phys. Rev. D}\ }\textbf {\bibinfo {volume} {102}},\ \bibinfo
  {pages} {122002} (\bibinfo {year} {2020})}\BibitemShut {NoStop}%
\bibitem [{\citenamefont {Bond}\ \emph {et~al.}(2016)\citenamefont {Bond},
  \citenamefont {Brown}, \citenamefont {Freise},\ and\ \citenamefont
  {Strain}}]{LivingRev}%
  \BibitemOpen
  \bibfield  {author} {\bibinfo {author} {\bibfnamefont {C.}~\bibnamefont
  {Bond}}, \bibinfo {author} {\bibfnamefont {D.}~\bibnamefont {Brown}},
  \bibinfo {author} {\bibfnamefont {A.}~\bibnamefont {Freise}},\ and\ \bibinfo
  {author} {\bibfnamefont {K.~A.}\ \bibnamefont {Strain}},\ }\bibfield  {title}
  {\bibinfo {title} {Interferometer techniques for gravitational-wave
  detection},\ }\href {https://doi.org/10.1007/s41114-016-0002-8} {\bibfield
  {journal} {\bibinfo  {journal} {Living Rev. Relativ.}\ }\textbf {\bibinfo
  {volume} {19}},\ \bibinfo {pages} {3} (\bibinfo {year} {2016})}\BibitemShut
  {NoStop}%
\end{thebibliography}%

\appendix
\section{2D PSD formalism}\label{app:2DPSD}
The two-dimensional power spectral density (PSD) is obtained by taking the two-dimensional Fourier transform of the surface height map $M(x,y)$ and computing its squared magnitude,
\begin{equation}
\mathrm{PSD_{\mathrm 2D}}
= \frac{|FFT_\mathrm{2D}|^2}{f_x f_y N_x N_y},
\end{equation}
where $f_x,f_y$ are the spatial sampling frequencies, and $N_x,N_y$ are the number of samples along each axis.
The resulting 2D spectrum is reduced to a one-dimensional representation by radial averaging over concentric rings in spatial-frequency space, defined by
\begin{equation}
f_R = \sqrt{f_x^2 + f_y^2}.
\end{equation}
This operation preserves the spectral power while compressing the two-dimensional distribution into a radially averaged profile under the assumption of approximate isotropy of the surface statistics. In this work we report the amplitude spectral density (ASD), defined as
\begin{equation}
\mathrm{ASD}(f_R) = \sqrt{\mathrm{PSD}(f_R)},
\end{equation}
which retains the same spectral information as the PSD while using more intuitive units.

\end{document}